\documentclass[aps,pra,twocolumn,superscriptaddress]{revtex4-2}
\usepackage{tikz}
\usepackage{xcolor}
\usepackage[percent]{overpic}
\usepackage{graphicx}% Include figure files
\usepackage{dcolumn}% Align table columns on decimal point
\usepackage{bm}% bold math
\usepackage{amsmath}
\usepackage{amssymb}
\usepackage{physics}
\usepackage{siunitx}
\usepackage[justification=raggedright,singlelinecheck=true]{caption}
\usepackage{subcaption}
\usepackage{hyperref}
\usepackage{ragged2e}
\preprint{APS/123-QED}

\newcommand{\Eq}[1]{Eq.~\eqref{#1}}

\newcommand{\Fig}[1]{Fig.~\ref{#1}}

\newcommand{\beq}{\begin{equation}}
\newcommand{\eeq}{\end{equation}}

\newcommand{\beqa}{\begin{eqnarray}}
\newcommand{\eeqa}{\end{eqnarray}}

\newcommand{\Beqa}{\begin{eqnarray*}}
\newcommand{\Eeqa}{\end{eqnarray*}}

\newcommand{\nn}{\nonumber}

\begin{document}

\title{Scatterings of ultracold atoms in mixed dimensions}% Force line breaks with \\

\author{Chenzheng Yu}
\email{cyu10@caltech.edu}
\affiliation{Division of Chemistry and Chemical Engineering, California Institute of Technology, Pasadena, California 91125, United States}

\author{Shina Tan}
\email{shinatan@pku.edu.cn}
\affiliation{International Center for Quantum Materials, Peking University, Beijing 100871, China}
\affiliation{Beijing Key Laboratory of Quantum Devices, Peking University, Beijing 100871, China}

\date{\today}% It is always \today, today,

\begin{abstract}
Based on previous studies in Y. Nishida and S. Tan, Phys. Rev. Lett. \textbf{101}, 170401 (2008) and Phys. Rev. A \textbf{82}, 062713 (2010), we investigate the scatterings of two ultracold atoms in mixed dimensions (with one atom being free to move in three dimensions, while the other atom being confined by some harmonic potential to quasi-two-dimensions or quasi-one-dimension), with particular emphasis on the low-energy regime. 
%We develop the scattering theories for 2D-3D and 1D-3D mixed-dimensional systems.
%Using the Green’s function method, we solve the Schr\"{o}dinger equation and derive an integral equation for the wave function.
We define the elastic and the inelastic scattering cross sections and many scattering parameters in mixed dimensions,
find their relationships, and numerically compute them. These numerical results demonstrate the presence of a series of resonances
as one varies $1/a$, where $a$ is the atomic scattering length. 
We show approximate formulas for the resonance positions when $a$ is positive and much smaller than the harmonic confinement length $l_\perp$.
For $|a|\ll  l_\perp$ we expand the scattering cross sections and the scattering parameters in powers of $a$.
\end{abstract}

\maketitle

%\tableofcontents
\section{\label{sec:level1} Introduction}

Scattering theory provides the microscopic link between interparticle interactions and experimentally measurable observables. In ultracold atomic gases, two-body scattering determines effective interactions and therefore underlies a broad spectrum of quantum phenomena ranging from few-body bound states \cite{bound_state} to strongly correlated many-body phases \cite{strongly_correlated}. Owing to the experimental control available in ultracold atoms, interaction strength can be continuously tuned through Feshbach resonances \cite{FESHBACH1958357,FESHBACH1962287,PhysRevLett.81.69,Feshbach_review}, while external trapping potentials in optical lattice allow the dimensionality of particle motion to be engineered with remarkable precision \cite{optical_lattice,2d_SOC,4d_QH}. Together, these capabilities have transformed ultracold atoms into an ideal platform for exploring quantum scattering in confined geometries beyond conventional three-dimensional free space.

Unlike free-space scattering, confinement fundamentally alters the relative motion of colliding particles. One of the most celebrated examples is the confinement-induced resonance (CIR), first predicted by Olshanii for quasi-one-dimensional systems \cite{Olshanii1998}, with subsequent studies addressing scattering in quasi-two-dimensional geometries \cite{PetrovShlyapnikov2001} and CIRs under transversely anisotropic confinement \cite{Peng2010Anisotropic}. Since then, scattering in confined geometries has become a central topic in ultracold-atom physics because it provides powerful tools for interaction engineering and reveals universal phenomena absent in free space \cite{CIR_th,CIR_exp}. 

Recent developments include the experimental observation of CIRs under strong three-dimensional confinement in an optical lattice \cite{Capecchi2023} and theoretical studies of how quasi-two-dimensional box confinement modifies two-body bound states \cite{Yang2024Box}. In spherical shell traps, coupling between center-of-mass and relative motion has been predicted to produce CIRs that can be tuned through the shell geometry \cite{CarmesinEfremov2025Shell}. Other approaches to interaction control include exploiting CIRs in mixtures with unequal transverse trapping frequencies to form weakly bound dimers \cite{Oghittu2025} and using Rabi coupling to shift CIR positions in confined bosonic mixtures \cite{TononiMassignan2026}. Confinement can also modify scattering symmetry, as demonstrated experimentally in orbitally active quasi-two-dimensional Fermi gases, where transverse orbital degrees of freedom give rise to an effective $s$-wave interaction channel \cite{Dale2024Orbital}.

Among various confined geometries, mixed-dimensional systems constitute a qualitatively distinct class of scattering problems \cite{PhysRevLett.101.170401,PhysRevA.82.062713,PhysRevA.79.060701,PhysRevLett.104.153202}. In these systems, different particles reside in spaces of different dimensionalities, which can be realized experimentally using species-selective optical potentials \cite{PhysRevLett.104.153202}. Because only one component experiences confinement, rotational symmetry is broken, giving rise to anisotropic scattering. Consequently, mixed-dimensional systems exhibit confinement-induced resonances and anisotropic scattering states that have no counterparts in homogeneous dimensions, making studies in this area considerably important.

A key experimental ingredient is species-selective confinement, which exploits the different optical responses of the two atomic species to control their trapping potentials separately. Appropriate choices of laser wavelength and trap geometry can strongly restrict the motion of one species while leaving the other effectively three-dimensional over the relevant energy scales. Such control has been demonstrated using species-selective optical tweezers for Rb-Cs atom pairs \cite{Brooks2021SpeciesSelective} and bichromatic optical trapping of Li-Cs mixtures \cite{Lippi2025SpeciesSelective}. More directly, Hewitt et al.\ realized a K impurity in a Rb bath using a species-selective optical tweezer and observed confinement-induced resonances in the 1D--3D regime \cite{Hewitt2024SpeciesSelective}. Related mixed-dimensional configurations can also be realized through state-dependent confinement of different electronic states of the same atomic species, as demonstrated by the observation of spin-exchange dynamics between itinerant and localized $^{171}$Yb atoms \cite{Ono2021SpinExchange}. The connection between confinement-controlled spin exchange and proposals for detecting Kondo physics further illustrates the relevance of confined scattering to quantum impurity simulations \cite{Cheng2022Kondo}.

The theoretical description of mixed-dimensional scattering was firstly proposed by Nishida and Tan, who formulated the zero-energy scattering theory for 2D-3D and 1D-3D mixtures \cite{PhysRevLett.101.170401,PhysRevA.82.062713}. They demonstrated that external confinement produces a series of confinement-induced resonances and introduced an effective scattering length that completely characterizes the scattering properties. This zero-energy framework has subsequently become the theoretical foundation for studies of universal mixed-dimensional quantum gases and related few-body problems.

Nishida and Tan solve the Schr\"odinger equation in the zero-energy limit \cite{PhysRevLett.101.170401,PhysRevA.82.062713}. Both the effective scattering length and the associated resonance condition are defined in the limit of vanishing collision energy, where only the leading asymptotic behavior of the scattering wave function survives.

From the perspective of scattering theory, however, finite collision energies are equally important \cite{collision}. In realistic experiments, particles generally collide with nonzero kinetic energies, and experimentally observable quantities—including scattering amplitudes, differential scattering cross sections, and total scattering cross sections, are inherently finite-energy concepts \cite{scattering_theory}. These quantities cannot be determined solely from the zero-energy effective scattering length.

Moreover, finite-energy scattering is expected to reveal new physical effects that are absent at the zero-energy limit. The scattered wave acquires a nontrivial energy dependence. The scattering cross sections and scattering parameters become energy dependent. Despite their fundamental importance, a systematic finite-energy scattering theory for mixed-dimensional systems has not yet been established.

In this work, we develop a finite-energy scattering theory for mixed-dimensional ultracold atoms and apply it to the experimentally relevant 2D-3D and 1D-3D geometries proposed by Nishida and Tan \cite{PhysRevLett.101.170401,PhysRevA.82.062713}. Specifically, we consider two distinguishable atoms, $A$ and $B$, interacting through a short-range $s$-wave interaction (with a range that can be neglected), characterized by a tunable $s$-wave scattering length $a$. 

\begin{figure}
    \centering
    \begin{minipage}[t]{0.23\textwidth}
        \includegraphics[width=\linewidth, trim=1.5cm 1.5cm 0.5cm 1.5cm, clip]{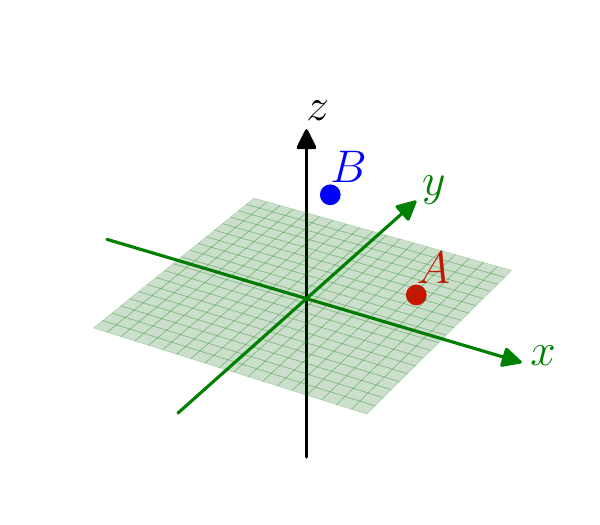}
        \caption*{2D-3D}
        \label{2D-3D}
    \end{minipage}
    \hfill
    \begin{minipage}[t]{0.23\textwidth}
        \includegraphics[width=\linewidth, trim=1.5cm 1.5cm 0.5cm 1.5cm, clip]{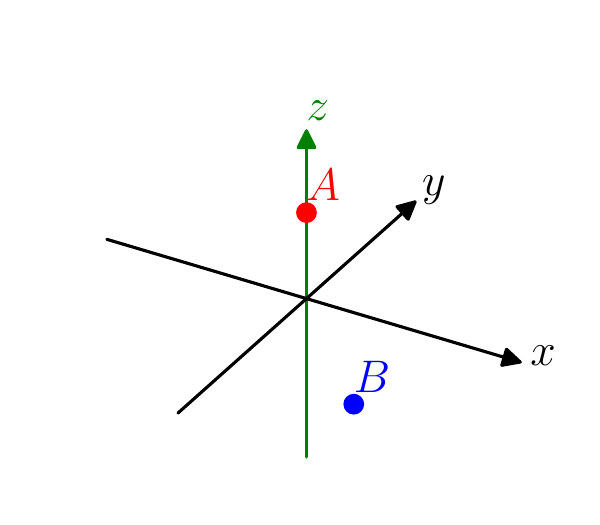}
        \caption*{1D-3D}
        \label{1D-3D}
    \end{minipage}
    \caption{(Left) 2D-3D mixed-dimensional system, in which the $A$ atom is confined in the $xy$ plane (2D), while the $B$ atom is free in 3D. (Right) 1D-3D mixed-dimensional system, in which the $A$ atom is confined along the $z$-axis (1D), while the $B$ atom is free in 3D.}
    \label{model}
\end{figure}

Our model is illustrated in Fig.~\ref{model}. We assume that the $A$ atom [with mass $M_A$ and Cartesian coordinates $(x_A,y_A,z_A)$] is harmonically trapped with angular frequency $\omega$ in the $z$ direction (for the 2D-3D mixture) or in the $x$ and $y$ directions (for the 1D-3D mixture), while the $B$ atom [with mass $M_B$ and Cartesian coordinates $(x_B,y_B,z_B)$] moves freely in three dimensions (3D). 

For later convenience, we define the mass ratio $u=M_A/M_B$, the reduced mass $\mu=M_AM_B/(M_A+M_B)$, and the harmonic oscillator length $l_\perp=\sqrt{\hbar/(M_A\omega)}$, where $\hbar$ is Planck's constant over $2\pi$. In our numerical calculations, we choose $u=6/40$, corresponding to a mixture of $A={}^6\rm Li$ and $B={}^{40}\rm K$.

Our theoretical analyses and numerical results for the 2D-3D and the 1D-3D mixtures are presented in Sec.~\ref{2D3D} and Sec.~\ref{sec:1D-3D} respectively. We summarize our findings in Sec.~\ref{conclusion}. Our results establish the finite-energy extension of the zero-energy theory developed by Nishida and Tan, providing a unified theoretical framework that connects threshold scattering with experimentally measurable finite-energy scattering processes in mixed-dimensional systems.

\section{2D-3D MIXTURE\label{2D3D}}
In this section, we assume that the $A$ atom is confined by the harmonic potential along the $z$ direction such that it is free to move in the $xy$ plane (2D), while the $B$ atom is free to move in 3D, as shown in the left graph in \Fig{model}. 

\subsection{Scattering Amplitude and Cross Section}
For the collision of the two atoms with energy $E$ in the frame in which the projection of the total momentum along the $xy$ plane is zero, the two-body wave function may be written as $\Psi(\bm\rho_{AB},z_A,z_B)$, where $\bm{\rho}_{AB}\equiv(x_A-x_B,y_A-y_B)$.
When the two-body distance $\sqrt{(z_A-z_B)^2+\rho_{AB}^2}>0$, $\Psi$ satisfies the Schr\"{o}dinger equation
\begin{equation}
H_0\Psi=E\Psi,
\label{eq1-1}
\end{equation}
where
\begin{align}\label{H0}
H_0=-\frac{\hbar^2\nabla_{\bm{\rho}_{AB}}^2}{2\mu}-\frac{\hbar^2}{2M_A}\frac{\partial^2}{\partial z_A^2}-\frac{\hbar^2}{2M_B}\frac{\partial^2}{\partial z_B^2}+\frac12M_A\omega^2z_A^2
\end{align}
is the free Hamiltonian.
When $\sqrt{(z_A-z_B)^2+\rho_{AB}^2}\to0$, $\Psi$ satisfies the Bethe-Peierls boundary condition \cite{PhysRevLett.93.143201,PhysRevLett.103.153202}
\begin{align}
\notag&\Psi(\bm{\rho}_{AB},z_A,z_B)\Big|_{z_A-z_B\to 0;\bm{\rho}_{AB}\to\bm{0}}=2\pi\sqrt ul_\perp^2\\&\times\Bigg[\frac{1}{\sqrt{(z_A-z_B)^2+\bm{\rho}_{AB}^2}}-\frac{1}{a}\Bigg]\chi(\frac{M_Az_A+M_Bz_B}{M_A+M_B}).
\label{eq1-5}
\end{align}
Using the relation
\begin{align}
    \notag&(-\frac{\hbar^2\nabla_{\bm{\rho}_{AB}}^2}{2\mu}-\frac{\hbar^2}{2M_A}\frac{\partial^2}{\partial z_A^2}-\frac{\hbar^2}{2M_B}\frac{\partial^2}{\partial z_B^2})\frac{1}{\sqrt{(z_A-z_B)^2+\bm{\rho}_{AB}^2}}\\
    \notag&=\frac{2\pi\hbar^2}{\mu}\delta(\bm\rho_{AB})\delta(z_A-z_B)\\
    &=2\pi(1+u)\hbar\omega l_\perp^2\delta(\bm\rho_{AB})\delta(z_A-z_B),
\end{align}
we obtain
\begin{align}
    \notag&(H_0-E)\Psi(\bm{\rho}_{AB},z_A,z_B)\Big|_{z_A-z_B\to 0;\bm{\rho}_{AB}\to\bm{0}}\\
    &=4\pi^2(1+u)\sqrt{u}\hbar\omega l_\perp^4\chi(z_A)\delta(\bm\rho_{AB})\delta(z_A-z_B).
    \label{2d-delta}
\end{align}
From Eqs.~\eqref{eq1-1}, \eqref{H0}, and \eqref{2d-delta}, we derive
\begin{align}
  (H_0-E)\Psi=4\pi^2(1+u)\sqrt{u}\hbar\omega l_\perp^4\chi(z_A)\delta(\bm\rho_{AB})\delta(z_A-z_B)
  \label{2D3D Schrodinger with delta}
\end{align}
when $\sqrt{(z_A-z_B)^2+\rho_{AB}^2}\geq0$. The solution to \Eq{2D3D Schrodinger with delta} can be written as
\begin{align}\label{Psi Green 2D3D}
\Psi=\psi_0+\int_{-\infty}^{+\infty} G_E(\bm{\rho}_{AB},z_A,z_B;0,z',z')\chi(z')dz',
\end{align}
where $\psi_0\equiv\psi_0(\bm{\rho}_{AB},z_A,z_B)$ represents the incident wave and satisfies the free Schr\"{o}dinger equation
\begin{align}
H_0\psi_0=E\psi_0,
\end{align}
and $G_E(\bm{\rho}_{AB},z_A,z_B;\bm{\rho}_{AB}',z_A',z_B')$ is the retarded Green function satisfying
\begin{align}
\notag&(H_0-E)G_E(\bm{\rho}_{AB},z_A,z_B;\bm{\rho}_{AB}',z_A',z_B')=4\pi^2(1+u)\sqrt{u}\\
&\times\hbar\omega l_\perp^4\delta(\bm{\rho}_{AB}-\bm{\rho}_{AB}')\delta(z_A-z_A')\delta(z_B-z_B').
\end{align}
If $E-\frac{\hbar\omega}{2}=\frac{\hbar^2q^2}{2M_B}\leq0$, $G_E(\bm{\rho}_{AB},z_A,z_B;0,z',z')$ can be written as \cite{PhysRevLett.101.170401}
\begin{align}
\notag
G_E &= \int_0^{+\infty}\frac{d\tau}{\tau^{\frac{3}{2}}}
\sqrt{\frac{e^{\tau}}{\sinh\tau}}
\exp\bigg[
   \frac{uq^2l_\perp^2}{2}\tau
   -\frac{(z_B-z')^2}{2l_{\perp}^2u\tau} \\
&   -\frac{(z_A^2+z'^2)\cosh\tau - 2z_Az'}{2l_{\perp}^2\sinh\tau}
   - \frac{\bm{\rho}_{AB}^2}{2l_{\perp}^2(1+u)\tau}
\bigg].
\label{eq1-4}
\end{align}
The right hand side of \Eq{eq1-4} can be analytically extended to $E>\frac{\hbar\omega}{2}$ by bypassing the branch points from above in the complex-$E$ plane, providing the correct formula for $G_E$ at these higher energies.

Requiring that the wave function in \Eq{Psi Green 2D3D} satisfies \Eq{eq1-5}, we derive an integral equation for $\chi(z)$:
\begin{align}
\notag&\frac{2\pi\sqrt ul_\perp^2}a\chi(z)+P\int_{-\infty}^{+\infty}  dz'\bigg[G_E(0,z,z;0,z',z')\chi(z')\\
&-\frac{2l_{\perp}^2u}{(z-z')^2(1+u)}\chi(z)\bigg]
=-\psi_0(0,z,z),
\label{eq1-6}
\end{align}
where $P\int$ is the principal value integral.

To study the scattering cross section in the 2D-3D mixed dimensional system, we focus on the case where the $A$ atom is in the $n$th excited state of the 1D harmonic potential before the scattering, so that
\begin{align}\label{psi0 2D-3D}
\psi_0(\bm{\rho}_{AB},z_A,z_B)=e^{i\bm{k}\cdot\widetilde{\bm{r}}_B}\phi_n(z_A),
\end{align}
\beq\label{E 2D3D}
E=\frac{\hbar^2k^2}{2M_B}+\Big(n+\frac{1}{2}\Big)\hbar\omega,
\eeq
where $\bm k$ denotes the relative incident wave vector in the rescaled coordinate $\widetilde{\bm{r}}_B=(-\sqrt{\frac{u}{1+u}}\bm{\rho}_{AB},z_B)$, and $\phi_n(z)$ is the normalized wave function of the $A$ atom in the 1D harmonic potential. Substituting \Eq{psi0 2D-3D} into \Eq{eq1-6}, we get $\chi(z)=\chi_n(k_z,z)$, where $k_z$ is the $z$ component of $\bm k$, and $\chi_n(k_z,z)$ satisfies the integral equation
\begin{align}
&\frac{2\pi\sqrt ul_\perp^2}a\chi_n(k_z,z)+P\int_{-\infty}^{+\infty}  dz'\bigg[G_E(0,z,z;0,z',z')\nonumber\\
&\times\chi_n(k_z,z')-\frac{2l_{\perp}^2u}{(z-z')^2(1+u)}\chi_n(k_z,z)\bigg]
=-e^{i k_z z}\phi_n(z).\label{2D chi n kz}
\end{align}
The $A$ atom may be in the $n'$th excited state after scattering.
At $\widetilde{r}_B\equiv|\widetilde{\bm{r}}_B|\gg l_\perp$, we can use \Eq{Psi Green 2D3D} to expand the wave function as 
\begin{align}\label{Psi 2D3D large rBtilde}
    \Psi=\psi_0+\sum_{n'}f_{n,n'}(\bm{k},\bm{k}')\phi_{n'}(z_A)\frac{e^{ik'\widetilde{r}_B}}{\widetilde{r}_B}+O(\widetilde{r}_B^{-1}),
\end{align}
where
\begin{align}
f_{n,n'}(\bm{k},\bm{k}')=2\pi\sqrt ul_\perp^2\int_{-\infty}^{+\infty} e^{-ik'_z z}\phi_{n'}(z)\chi_n(k_z,z)dz
    \label{2d-3d amp}
\end{align}
is the scattering amplitude, the direction of $\bm{k}'$ in \Eq{Psi 2D3D large rBtilde} is the same as the direction of $\widetilde{\bm{r}}_B$, 
 the magnitude of $\bm{k}'$ is determined by the energy conservation:
\begin{align}\label{E 2D3D'}
E=\frac{\hbar^2k'^2}{2M_B}+\Big(n'+\frac{1}{2}\Big)\hbar\omega,
\end{align}
and $k'_z$ is the $z$ component of $\bm k'$.
For a real scattering process, $k'>0$. So according to Eqs.~\eqref{E 2D3D} and \eqref{E 2D3D'}, we need $\frac{\hbar^2k^2}{2M_B}>(n'-n)\hbar\omega$. 

We can show that the scattering amplitude satisfies a time reversal symmetry:
\beq\label{f 2D symmetry}
f_{n,n'}(\bm k,\bm k')=f_{n',n}(-\bm k',-\bm k).
\eeq
To prove \Eq{f 2D symmetry}, we first swap $n$ and $n'$, change $\bm k$ to $-\bm k'$, and change $\bm k'$ to $-\bm k$ in \Eq{2d-3d amp} to obtain
\begin{equation}
f_{n',n}(-\bm{k}',-\bm{k})=2\pi\sqrt ul_\perp^2\int_{-\infty}^{+\infty} e^{ik_zz}\phi_{n}(z)\chi_{n'}(-k'_z,z)dz,
\end{equation}
where $\chi_{n'}(-k'_z,z)$ satisfies the integral equation
\begin{align}
&\frac{2\pi\sqrt ul_\perp^2}a\chi_{n'}(-k'_z,z)+P\int_{-\infty}^{+\infty}  dz'\bigg[G_E(0,z,z;0,z',z')\nonumber\\
&\times\chi_{n'}(-k'_z,z')\nonumber-\frac{2l_{\perp}^2u}{(z-z')^2(1+u)}\chi_{n'}(-k'_z,z)\bigg]\\
&=-e^{-ik'_z z}\phi_{n'}(z).
\label{2d chi'}
\end{align}
Multiplying \Eq{2D chi n kz} by $2\pi\sqrt{u}l_\perp^2\chi_{n'}(-k'_z,z)$ and integrating over $z$, multiplying \Eq{2d chi'} by $2\pi\sqrt{u}l_\perp^2\chi_n(k_z,z)$ and integrating over $z$, and substracting the two resultant equations, 
and using the relation
\beq
G_E(0,z,z;0,z',z')=G_E(0,z',z';0,z,z),
\eeq
we get $f_{n,n'}(\bm{k},\bm{k}')-f_{n',n}(-\bm{k}',-\bm{k})=0$.
%\begin{align}
%    \notag&f_{n,n'}(\bm{k},\bm{k}')-f_{n',n}(-\bm{k}',-\bm{k})\\
%    \notag=&2\pi\sqrt{u}l_\perp^2P\int_{-\infty}^{+\infty}dz\int_{-\infty}^{+\infty}dz'\Big[\chi'(z)G_E(0,z,z;0,z',z')\chi(z')\\
%    \notag&-\chi(z)G_E(0,z,z;0,z',z')\chi'(z')\Big]\\
%    =&0.
%    \label{prove}
%\end{align}

The scattering cross section for the process in which the $A$ atom is in the $n$th ($n'$th) excited state of the harmonic oscillator potential
before (after) the scattering is
\begin{align}
\notag\sigma_{n,n'}(\bm k)=&\frac{k'}{k}\int_0^{2\pi}d\phi'\int_0^\pi\sin\theta'd\theta'\Big|f_{n,n'}(\bm{k},\bm{k}')\Big|^2\\
\notag=&16\pi^3ul_\perp^4\frac{k'}{k}\int_{-\infty}^{+\infty}dz\int_{-\infty}^{+\infty}dz'j_0[k'(z-z')]\\
&\times\phi_{n'}(z)\chi_n(k_z,z)\phi_{n'}(z')\chi_n^*(k_z,z'),
\label{sigma n n' 2D3D}
\end{align}
where $(\theta',\phi')$ represents the direction of $\bm k'$ such that $k_x'=k'\sin\theta'\cos\phi'$,
$k_y'=k'\sin\theta'\sin\phi'$, $k_z'=k'\cos\theta'$, and $j_l(\xi)$ is the spherical Bessel function. If $n=0$ ($n'=0$), the $A$ atom is in the ground state of the harmonic oscillator potential before (after) the scattering. $\sigma_{n,n}$ is the elastic scattering cross section, and $\sigma_{n,n'}$ for $n\neq n'$ is the inelastic scattering cross section. 

The above derivation generalizes the asymptotic scattering state from the zero-energy limit to arbitrary collision energies. Unlike the zero-energy theory, where the scattering process is completely characterized by a single effective scattering length, the present formulation naturally leads to energy-dependent scattering amplitudes and cross sections that can be directly compared with scattering experiments.
\begin{figure*}[t]
    \centering
    \begin{minipage}[t]{0.325\textwidth}
        \includegraphics[width=\linewidth]{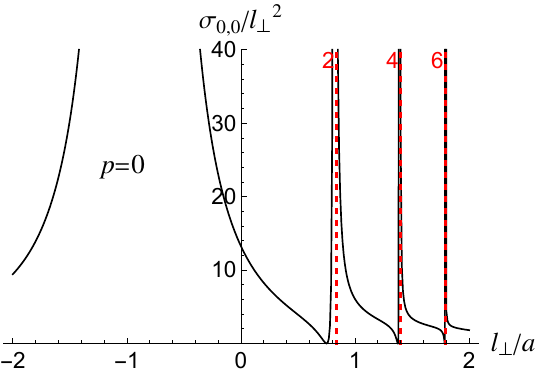}
    \end{minipage}
    \hfill
    \begin{minipage}[t]{0.325\textwidth}
        \includegraphics[width=\linewidth]{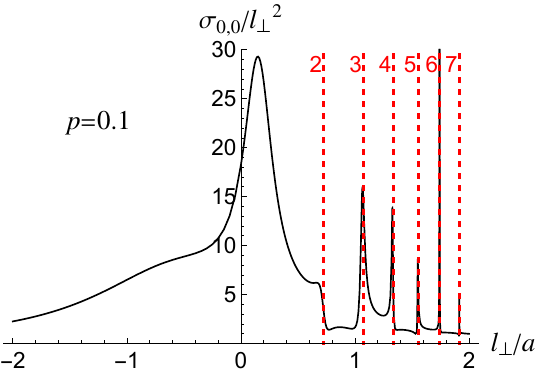}
    \end{minipage}
    \hfill
    \begin{minipage}[t]{0.325\textwidth}
        \includegraphics[width=\linewidth]{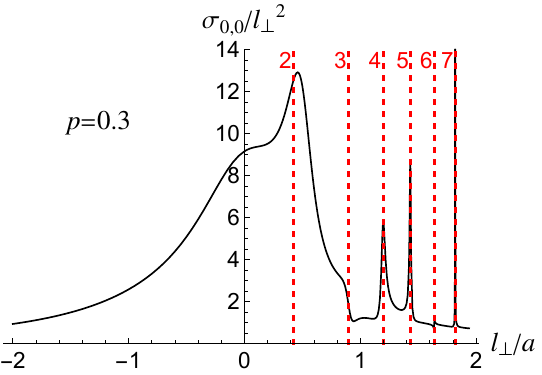}
    \end{minipage}
    \hfill\begin{minipage}[t]{0.325\textwidth}
        \includegraphics[width=\linewidth]{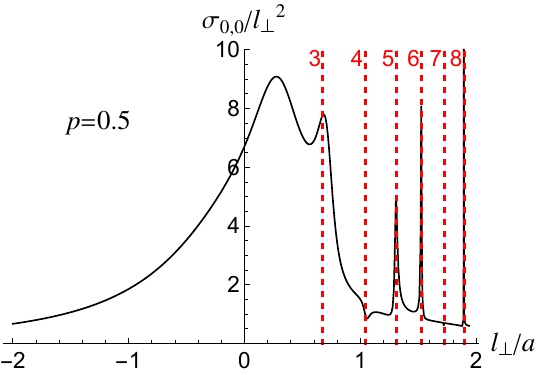}
    \end{minipage}
    \hfill
    \begin{minipage}[t]{0.325\textwidth}
        \includegraphics[width=\linewidth]{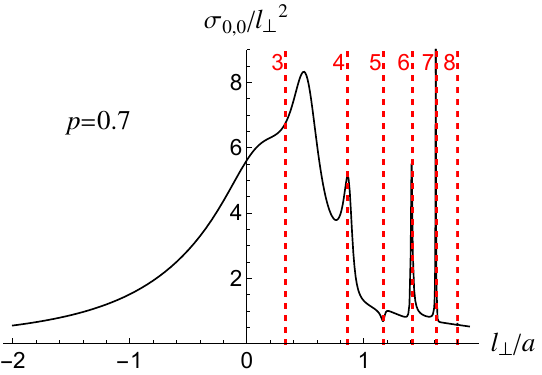}
    \end{minipage}
    \hfill
    \begin{minipage}[t]{0.325\textwidth}
        \includegraphics[width=\linewidth]{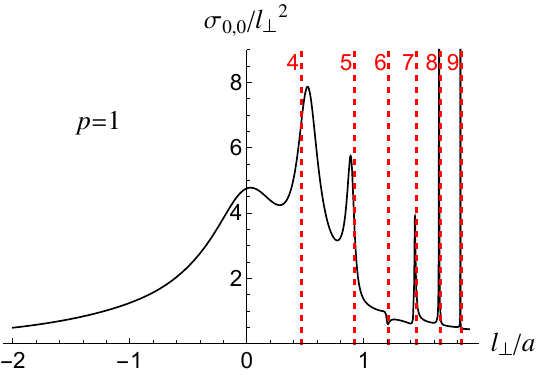}
    \end{minipage}
    \hfill
    \begin{minipage}[t]{0.325\textwidth}
        \includegraphics[width=\linewidth]{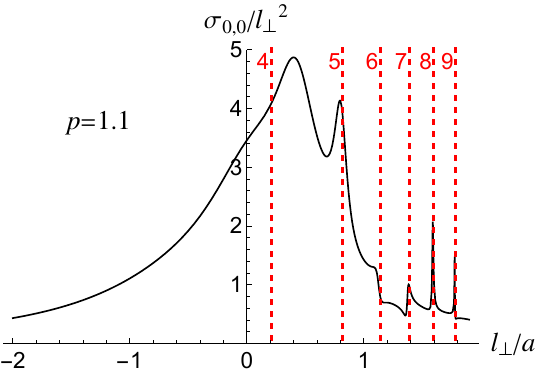}
    \end{minipage}
    \hfill
    \begin{minipage}[t]{0.325\textwidth}
        \includegraphics[width=\linewidth]{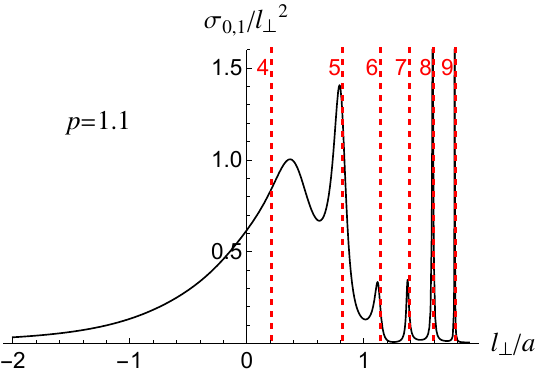}
    \end{minipage}
    \hfill
    \begin{minipage}[t]{0.325\textwidth}
        \includegraphics[width=\linewidth]{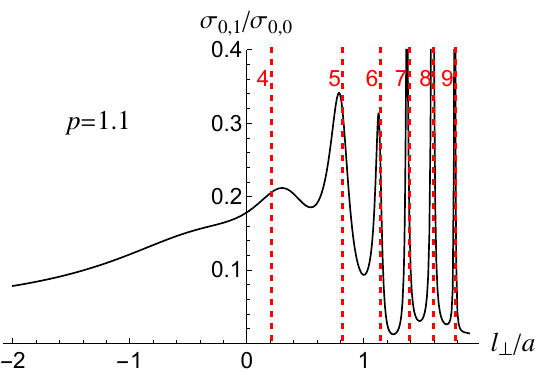}
    \end{minipage}
    \caption{The elastic scattering cross section $\sigma_{0,0}$ for $p=0,0.1,0.3,0.5,0.7,1,1.1$, the inelastic scattering cross section $\sigma_{0,1}$ for $p=1.1$, and the ratio $\sigma_{0,1}/\sigma_{0,0}$ for $p=1.1$ in 2D-3D mixed dimensional system. $p$ is defined in \Eq{eq1-13}. In all the graphs we assume that the incident wave vector $\bm{k}$ is along the $z$ axis and the mass ratio is $u=0.15$. The red dashed lines represent the approximate resonance positions according to \Eq{eq1-15}. The red number at the top of each red dashed line represents the value of the quantum number $n_d$ in \Eq{eq1-15}.}
    \label{fig1-1}
\end{figure*}
\begin{figure*}[t]
    \centering        \includegraphics[width=\linewidth]{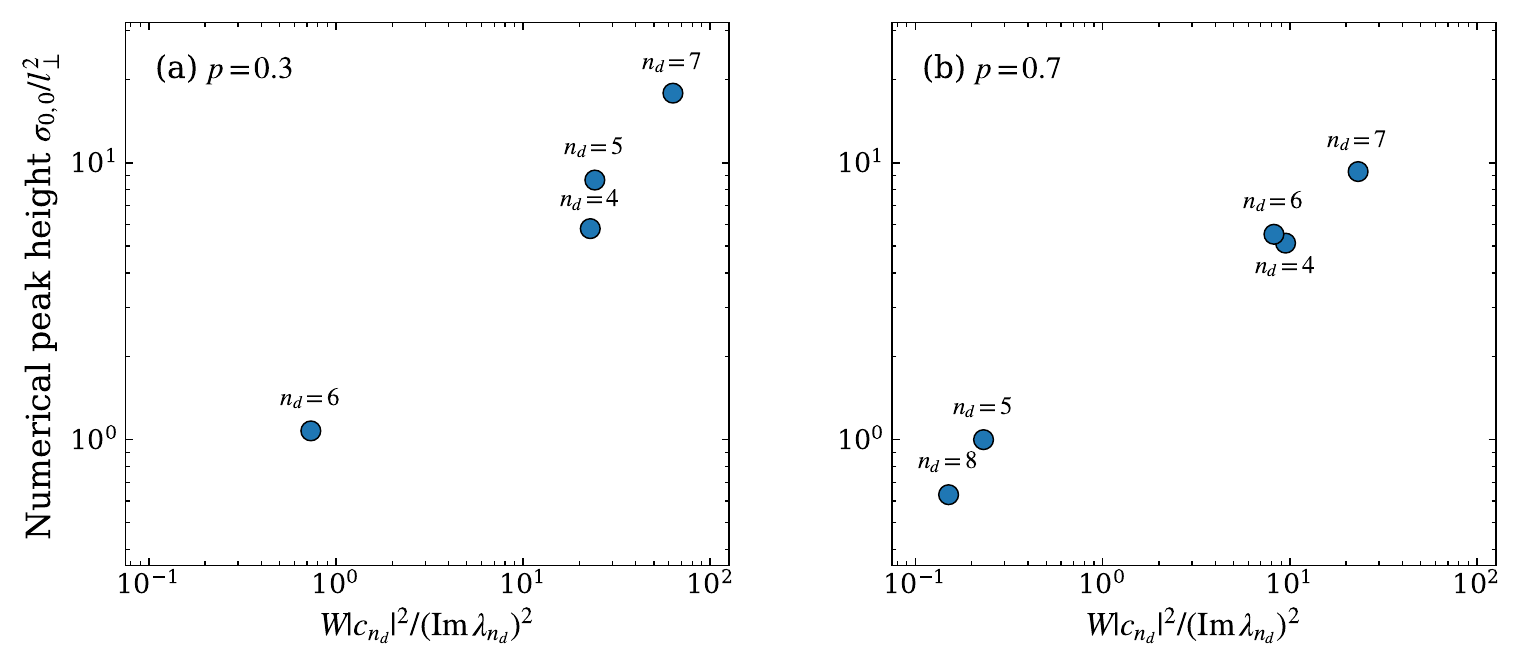}
    \caption{Correlation between the numerically calculated resonance peak height $\sigma_{0,0}/l_\perp^2$ and the resonant-mode contribution $W_{n,n'}|c_{n_d}|^2/(\mathrm{Im}\lambda_{n_d})^2$ for (a) $p=0.3$ and (b) $p=0.7$. Each point corresponds to the height of the $n_d$th resonance. The overall positive correlation demonstrates that the different heights of the finite-energy resonance strengths are largely governed by the weighted projection strength $W_{n,n'}|c_{n_d}|^2$ and $\mathrm{Im}\lambda_{n_d}$, as shown in \Eq{sigma_resonance 2d}.}
    \label{2d-resonance}
\end{figure*}

\begin{figure*}[t]
    \centering
    \begin{minipage}[t]{0.48\textwidth}
        \includegraphics[width=\linewidth]{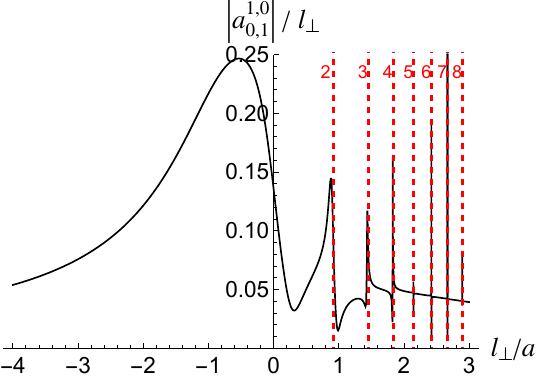}
    \end{minipage}
    \hfill
    \begin{minipage}[t]{0.48\textwidth}
        \includegraphics[width=\linewidth]{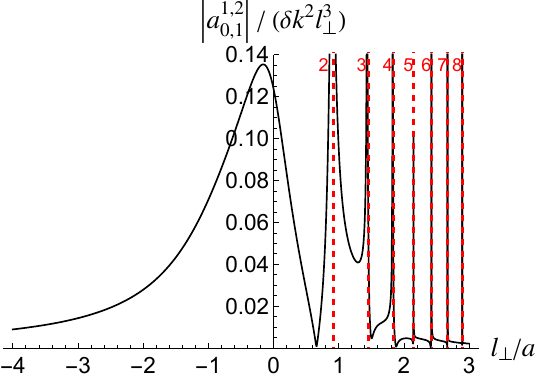}
    \end{minipage}
    \hfill
    \begin{minipage}[t]{0.48\textwidth}
        \includegraphics[width=\linewidth]{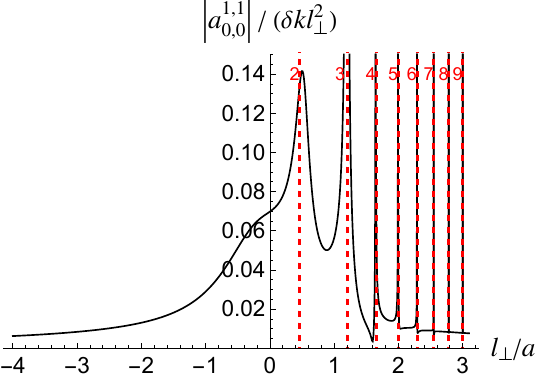}
    \end{minipage}
    \hfill\begin{minipage}[t]{0.48\textwidth}
        \includegraphics[width=\linewidth]{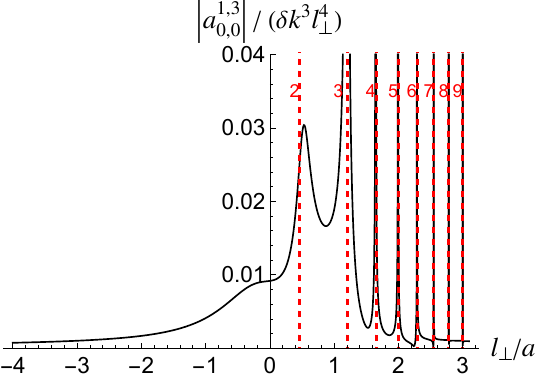}
    \end{minipage}
    \caption{The scattering parameters $a_{0,1}^{1,0}$, $a_{0,1}^{1,2}$, $a_{0,0}^{1,1}$, $a_{0,0}^{1,3}$ in the 2D-3D mixed dimensional system. The initial kinetic energy is set as \Eq{eq1-21} $(p\approx1)$ The mass ratio is $u=0.15$. The red dashed lines represent the approximate resonance positions according to \Eq{eq1-15}. The red number at the top of each red dashed line represents the value of the quantum number $n_d$ in \Eq{eq1-15}.}
    \label{fig1-2}
\end{figure*}

\begin{figure*}[t]
    \centering
    \begin{minipage}[t]{0.49\textwidth}
        \includegraphics[width=\linewidth]{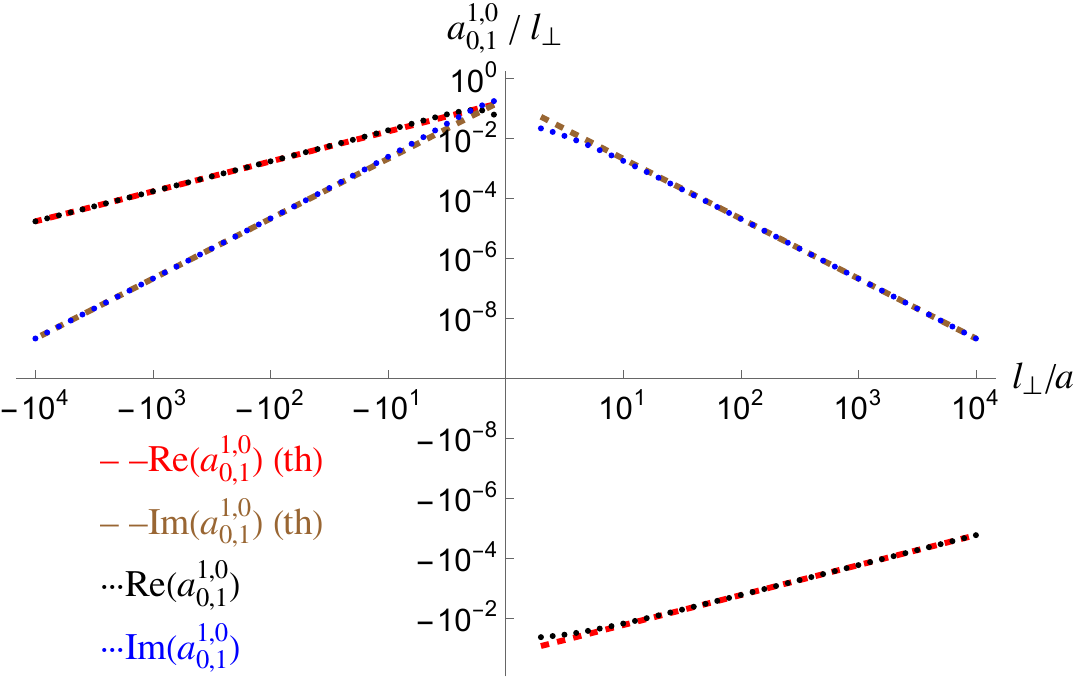}
    \end{minipage}
    \hfill
    \begin{minipage}[t]{0.49\textwidth}
        \includegraphics[width=\linewidth]{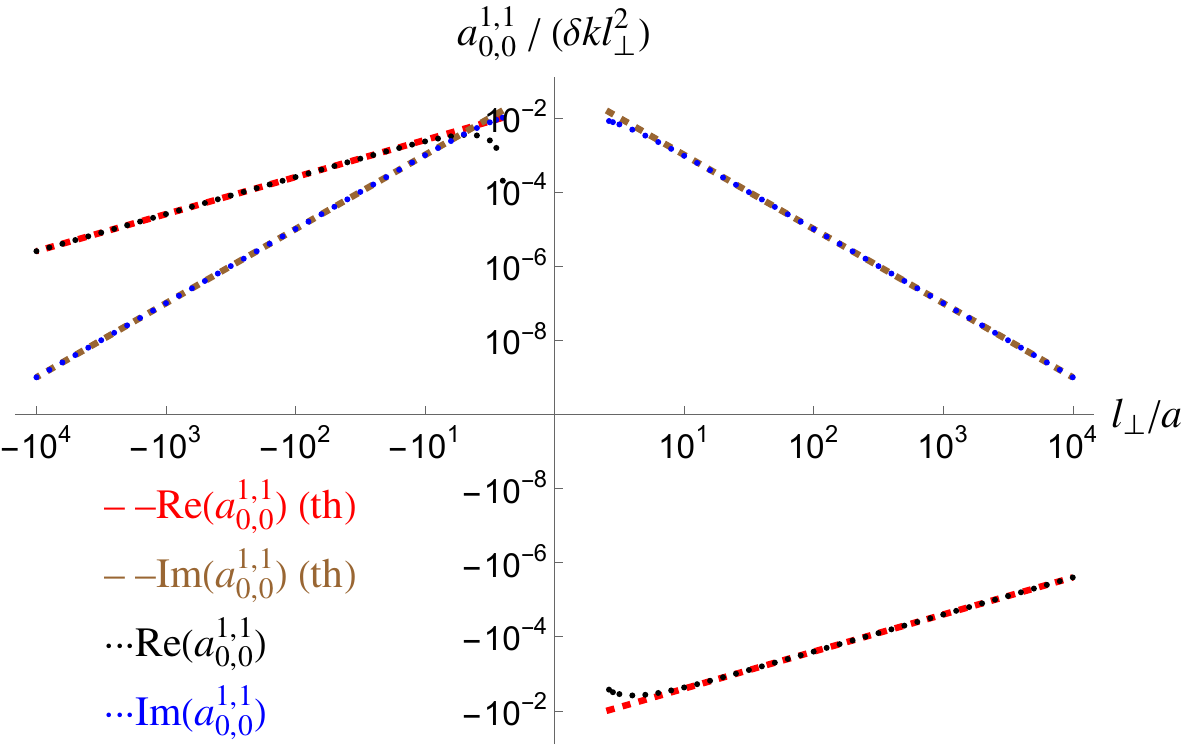}
    \end{minipage}
    \begin{minipage}[t]{0.45\textwidth}
        \includegraphics[width=\linewidth]{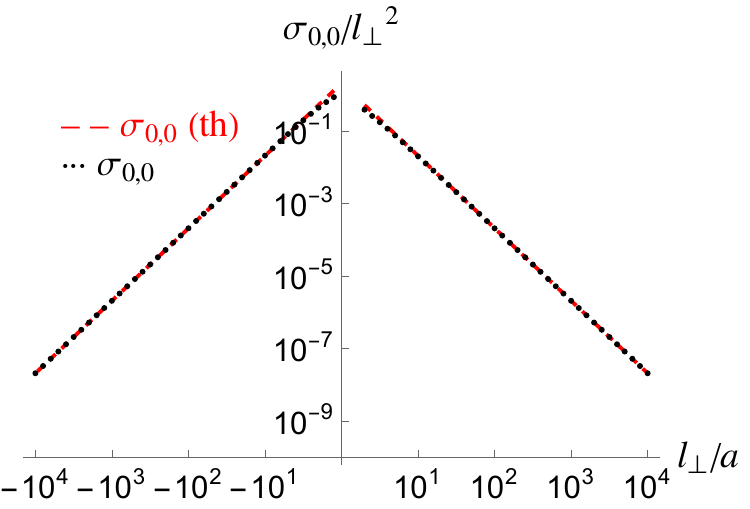}
    \end{minipage}
    \hfill
    \begin{minipage}[t]{0.45\textwidth}
        \includegraphics[width=\linewidth]{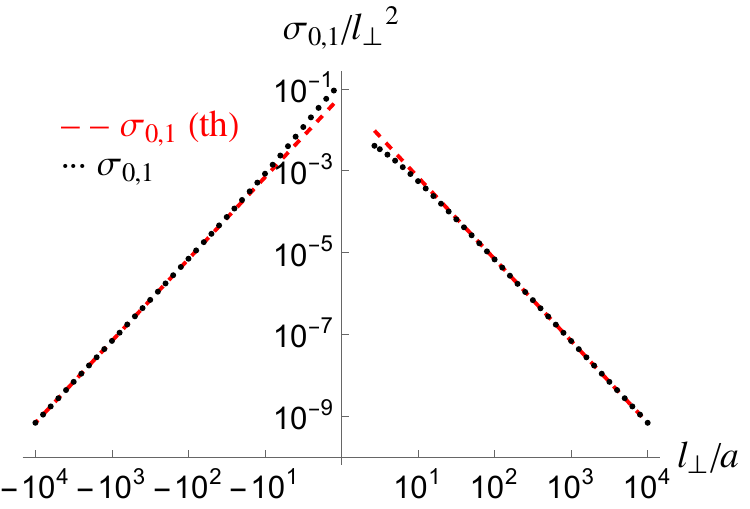}
    \end{minipage}
    \caption{Comparison between the numerical solutions and asymptotic solutions for the scattering parameters and cross sections in the 2D-3D mixed dimensional system away from the resonances. The top graphs show $a_{0,1}^{1,0}$ (left) and $a_{0,0}^{1,1}$ (right) for $p\to1$ and mass ratio $u=0.15$. The black dot-dashed lines and blue dot-dashed lines represent the real part and the imaginary part of the numerical results, while the red dashed lines and brown dashed lines represent the real part and the imaginary part of the asymptotic results from Eqs.~\eqref{Re a} and \eqref{Im a}. The bottom graphs show $\sigma_{0,0}$ (left) and $\sigma_{0,1}$ (right) for $p=1.1$ and $u=0.15$. The black dot-dashed lines represent the numerical results, while the red dashed lines represent the asymptotic results from \Eq{approximate sigma 2d}.}
    \label{fig1-3}
\end{figure*}

\subsection{Resonances}
We define a dimensionless parameter
\begin{align}
    p=\hbar^2k^2/(2M_B\hbar\omega).
    \label{eq1-13}
\end{align}
We numerically solve \Eq{2D chi n kz} to determine $\chi_n(k_z,z)$ and then use \Eq{sigma n n' 2D3D} to compute the scattering cross sections
for various energies and various interaction strengths, assuming that $\bm k$ is along the $z$ direction and that $n=0$, and plot our results in
\Fig{fig1-1}. These results contain a series of resonances as we vary $l_\perp/a$. The resonance positions change significantly as the collision energy increases. For small and positive $a$, the $A$ atom and the $B$ atom can form a weakly bound dimer with internal energy 
\begin{align}
    E_d=-\frac{\hbar^2}{2\mu a^2}
    \label{eq1-14}
\end{align}
in free space. We find that most resonance positions are approximately determined by \cite{PhysRevA.82.062713}
\begin{align}
    E=(n_d+\frac{1}{2})\sqrt{\frac{M_A}{M_A+M_B}}\hbar\omega+E_d,
\end{align}
which leads to
\begin{align}
\frac{l_\perp}{a}=\sqrt{\frac2{1+u}\bigg[\Big(n_d+\frac{1}{2}\Big)\sqrt{\frac{u}{1+u}}-p-n-\frac{1}{2}\bigg]},
\label{eq1-15}
\end{align}
where $n_d$ is a nonnegative integer and represents the quantum number of the energy eigenstate of the $AB$ molecule (weakly bound dimer) in the harmonic potential. The resonance positions are well described by \Eq{eq1-15} at $l_\perp/a\gg 1$, where the interaction is weak and the resonances originate from the coupling of the weakly bound dimer. When $l_\perp/a$ is small positive or negative, \Eq{eq1-15} is no longer valid. As a result, the resonances in that region cannot be captured by the approximate formulas. For example, in \Fig{fig1-1}, an additional resonance appears at $l_\perp/a=-0.88$ in the $p=0$ case, and a resonance appears at $l_\perp/a=0.15$ in the $p=0.1$ case.

When $p=0$, the integral kernel in \Eq{2D chi n kz} is real and symmetric, and the resonance peaks diverge when the resonance condition is satisfied. The resonances corresponding to odd $n_d$ disappear because in this case $\Psi(\bm\rho_{AB},-z_A,-z_B)=\Psi(\bm\rho_{AB},z_A,z_B)$. 

At finite collision energies ($p>0$), the Green’s function acquires an imaginary part, so the kernel of the integral equation \Eq{2D chi n kz} remains symmetric but is no longer Hermitian. As a consequence, the resonances no longer exhibit divergent peaks but instead appear with finite heights, and some resonances can even be strongly suppressed. For example, the $n_d=6$ peak in the $p=0.3$ case, the $n_d=5$ peak and the $n_d=8$ peak in the $p=0.5$ case are strongly suppressed. 

To further understand the different heights of the finite-energy resonances at $l_\perp/a\gg1$, we expand $\chi_n(k_z,z)$ in terms of the eigenfunctions of the integration kernel. Let the eigenvalues and eigenfunctions of the integration kernel in \Eq{2D chi n kz} be $\lambda_{n_d}$ and $\Phi_{n_d}(z)$ respectively, where $n_d=0,1,2,\dots$.
For $n_d\gg1$, $\Phi_{n_d}(z)$ is approximately equal to the energy eigenfunction of the $AB$ dimer in the harmonic oscillator potential: 
\begin{align}
    \notag&\Phi_{n_d}(z)\approx\frac{1}{\sqrt{2^{n_d}n_d!}}\bigg(\frac{1}{\pi l_\perp^2}\sqrt{\frac{1+u}{u}}\bigg)^{1/4}H_{n_d}\bigg(\Big(\frac{1+u}{u}\Big)^{1/4}\frac{z}{l_\perp}\bigg)\\
    &\hspace{1.5cm}\times\exp(-\sqrt{\frac{1+u}{u}}\frac{z^2}{2l_\perp^2}),
\end{align}
where $H_{n_d}(z)$ is the Hermite polynomial.
%We discretize the integral equation and numerically obtain the eigenvalues $\lambda_{n_d}$. 
The resonance occurs when 
\begin{align}
    \mathrm{Re}\lambda_{n_d}+\frac{2\pi\sqrt{u}l_\perp^2}{a}=0.
\end{align}
At this resonance, $\chi_n(k_z,z)$ can be decomposed as 
\begin{align}
    \chi_n(k_z,z)=\frac{ic_{n_d}}{\mathrm{Im}\lambda_{n_d}}\Phi_{n_d}(z)+\eta_{n_d}(k_z,z),
\end{align}
where
%\begin{align}
%    \notag&\Phi_{n_d}(z)=\frac{1}{\sqrt{2^{n_d}n_d!}}\bigg(\frac{1}{\pi l_\perp^2}\sqrt{\frac{1+u}{u}}\bigg)^{1/4}H_{n_d}\bigg(\Big(\frac{1+u}{u}\Big)^{1/4}\frac{z}{l_\perp}\bigg)\\
%    &\hspace{1.5cm}\times\exp(-\sqrt{\frac{1+u}{u}}\frac{z^2}{2l_\perp^2})
%\end{align}
%is the wave function of the $AB$ dimer,
$\eta_{n_d}(k_z,z)$ is a linear combination of the other eigenfunctions of the integration kernel. $c_{n_d}$ characterizes the projection of the incident wave onto $\Phi_{n_d}(z)$:
\begin{align}
    c_{n_d}=\int_{-\infty}^{+\infty}dz\Phi_{n_d}(z)e^{ik_zz}\phi_n(z).
\end{align}
The scattering cross section at the $n_d$th resonance is given by
\begin{align}
    \sigma_{n,n'}(\bm k)=\frac{|c_{n_d}|^2W_{n,n'}(\bm k,n_d)}{(\mathrm{Im}\lambda_{n_d})^2}+s_{n,n'}(\bm k,n_d),
    \label{sigma_resonance 2d}
\end{align}
where
\begin{align}
    \notag W_{n,n'}(\bm k,n_d)=&16\pi^3ul_\perp^4\frac{k'}{k}\int_{-\infty}^{+\infty}dz\int_{-\infty}^{+\infty}dz'j_0[k'(z-z')]\\
    &\times\phi_{n'}(z)\Phi_{n_d}(z)\phi_{n'}(z')\Phi_{n_d}(z'),
\end{align}
is the contribution from $\Phi_{n_d}$, and $s_{n,n'}(\bm k,n_d)$ is the contribution from the other eigenfunctions. \Eq{sigma_resonance 2d} shows that the resonant contribution is governed by the weighted projection strength $W_{n,n'}|c_{n_d}|^2$ and the imaginary part of the corresponding eigenvalue $\lambda_{n_d}$.

\Fig{2d-resonance} shows the correlation between the numerically calculated resonance peak height $\sigma_{0,0}/l_\perp^2$ and the resonant-mode contribution $W_{n,n'}|c_{n_d}|^2/(\mathrm{Im}\lambda_{n_d})^2$ for (a) $p=0.3$ and (b) $p=0.7$. Each point corresponds to the height of the $n_d$th resonance. Resonances with larger $W_{n,n'}|c_{n_d}|^2$ and smaller $\mathrm{Im}\lambda_{n_d}$ generally exhibit larger numerical peak heights. Conversely, resonances with smaller weighted projection strengths and larger imaginary parts tend to be suppressed. In particular, the $n_d=6$ resonance for $p=0.3$, as well as the $n_d=5$ and $n_d=8$ resonances for $p=0.7$, are characterized by relatively small weighted projection strengths $W_{n,n'}|c_{n_d}|^2$ and relatively large $\mathrm{Im}\lambda_{n_d}$. These resonances are strongly suppressed and appear only as weak peaks in \Fig{fig1-1}.

These finite-energy effects are absent in the zero-energy theory and constitute one of the characteristic signatures of mixed-dimensional scattering beyond the zero-energy limit.

\subsection{Scattering Parameters}
To understand the scatterings in which the incident wave may \emph{not} be along the $z$ direction, we do a partial wave expansion of the $\psi_0$ defined in \Eq{psi0 2D3D}:
\begin{align}\label{psi0 2D3D}
\psi_0&=\sum_{l=0}^\infty\sum_{m=-l}^l i^l\sqrt{4\pi(2l+1)}{Y_l^{m}}^*(\theta_0,\phi_0)\nn\\
&\mspace{100mu}\times\psi_0^{l,m}(\bm\rho_{AB},z_A,z_B),
\end{align}
\beq
\psi_0^{l,m}\equiv\sqrt{\frac{4\pi}{2l+1}}\phi_n(z_A)j_l(k\widetilde{r}_B)Y_l^m(\theta,\phi),
\eeq
where $(\theta_0,\phi_0)$ represents the direction of $\bm k$ such that $k_x=k\sin\theta_0\cos\phi_0$,
$k_y=k\sin\theta_0\sin\phi_0$, $k_z=k\cos\theta_0$, and
$(\theta,\phi)$ represents the direction of $\widetilde{\bm{r}}_B$ such that $\widetilde{r}_{Bx}=\widetilde{r}_{B}\sin\theta\cos\phi$, $\widetilde{r}_{By}=\widetilde{r}_{B}\sin\theta\sin\phi$, and $\widetilde{r}_{Bz}=\widetilde{r}_{B}\cos\theta$.  Since the scattered wave [the second term on the right hand side of \Eq{Psi Green 2D3D}] depends
linearly on the incident wave $\psi_0(\bm\rho_{AB},z_A,z_B)$, we only need to determine the two-body wave function for the incident wave $\psi_0^{l,m}$. 
Since $\psi^{l,m}_0(0,z,z)=0$ for $m\ne0$, there is \emph{no} scattered wave for an incident partial wave with $m\ne0$.
Substituting \Eq{psi0 2D3D} into \Eq{eq1-6}, and considering that $\psi^{l,0}_0(0,z,z)=\phi_n(z)j_l(kz)$, we find
\begin{align}\label{chi expand 2D3D}
\chi(z)=\sum_{l=0}^\infty i^l(2l+1)P_l(\cos\theta_0)\chi_{n,l}(k,z),
\end{align}
where $P_l$ is the Legendre polynomial, and $\chi_{n,l}(k,z)$ satisfies the integral equation
\begin{align}
\notag&\frac{2\pi\sqrt ul_\perp^2}a\chi_{n,l}(k,z)+P\int_{-\infty}^{+\infty}  dz'\bigg[G_E(0,z,z;0,z',z')\\
\notag&\times\chi_{n,l}(k,z')-\frac{2l_{\perp}^2u}{(z-z')^2(1+u)}\chi_{n,l}(k,z)\bigg]\\
&=-\phi_n(z)j_l(kz).
\label{chi n l 2D3D}
\end{align}
Substituting \Eq{chi expand 2D3D} into \Eq{Psi Green 2D3D}, we get
\begin{align}
    \Psi=\psi_0+\sum_{l=0}^{+\infty}i^l(2l+1)P_l(\cos\theta_0)\Psi_{n}^l,
\end{align}
where
\begin{align}
    \Psi_{n}^l=\int_{-\infty}^{+\infty} G_E(\bm{\rho}_{AB},z_A,z_B;0,z',z')\chi_{n,l}(k,z')dz'.
\end{align}
$\Psi_{n}^l$ can be partial-wave expanded at a large distance $|\widetilde{\bm{r}}_B|\gg l_\perp$: 
\begin{align}
\Psi_{n}^l=\sum_{n'}\sum_{l'=0}^{+\infty}a_{n,l}^{n',l'}(k)\phi_{n'}(z_A)\frac{e^{ik'\widetilde{r}_B}}{i^{l'}\widetilde{r}_B}P_{l'}(\cos\theta')+O(\widetilde{r}_B^{-1}),
\end{align}
where
\begin{equation}
a_{n,l}^{n',l'}(k)=2(2l'+1)\pi\sqrt ul_\perp^2\int_{-\infty}^{+\infty}\phi_{n'}(z)j_{l'}(k'z)\chi_{n,l}(k,z)dz
\label{2d-3d parameter}
\end{equation}
is the scattering parameter.
$a_{n,l}^{n',l'}(k)=0$ if $n+l-n'-l'$ is an odd number.

We can prove that
\begin{equation}
a_{n,l}^{n',l'}(k)=\frac{2l'+1}{2l+1}a_{n',l'}^{n,l}(k'),
\end{equation}
where $k$ and $k'$ satisfy Eqs.~\eqref{E 2D3D} and \eqref{E 2D3D'} respectively for any certain energy $E$.
The proof is similar to our proof of \Eq{f 2D symmetry}.

The scattering amplitude and the scattering cross section can be expressed in terms of the scattering parameters:
\begin{align}
f_{n,n'}(\bm{k},\bm{k}')&=\sum_{l=0}^{+\infty}\sum_{l'=0}^{+\infty}i^{l-l'}(2l+1)P_l(\cos\theta_0)P_{l'}(\cos\theta')\nn\\
&\mspace{100mu}\times a_{n,l}^{n',l'}(k),
\end{align}
\begin{align}
    \sigma_{n,n'}(\bm k)=\frac{k'}{k}\sum_{l'=0}^{+\infty}\frac{4\pi}{2l'+1}\Bigg|\sum_{l=0}^{+\infty}i^{l}(2l+1)P_l(\cos\theta_0)
    a_{n,l}^{n',l'}(k)\Bigg|^2.
    \label{sigma in a 2d3d}
\end{align}

The scattering parameters $a_{0,0}^{0,0}(k)$ and $a_{0,1}^{0,1}(k)$ in the limit $k\approx0$ have been numerically computed in 
Ref.~\cite{PhysRevLett.101.170401,PhysRevA.82.062713}. Here we focus on $k>0$. \Fig{fig1-2} shows the scattering parameters $a_{0,1}^{1,0}(k)$, $a_{0,1}^{1,2}(k)$, $a_{0,0}^{1,1}(k)$, $a_{0,0}^{1,3}(k)$ for $p$ being slightly greater than 1:
\begin{align}
    \frac{\hbar^2k^2}{2M_B}=\hbar\omega+\frac{\hbar^2\delta k^2}{2M_B}\approx\hbar\omega\quad(p\approx1),
    \label{eq1-21}
\end{align}
where $\delta k$ is a small positive number. According to Eqs.~\eqref{2d-3d parameter} and \eqref{sigma in a 2d3d}, in the limits $\delta k\to 0^+$,
\begin{align}
    a_{0,l}^{1,l'}(k)\propto\delta k^{l'},
\end{align}
and 
\begin{align}
    \sigma_{0,1}(\bm k)\propto\delta k.
\end{align}
The scattering parameters $a_{n,l}^{n',l'}(k)$ also contain a series of resonances as we vary $l_\perp/a$. These resonances are well described by \Eq{eq1-15} in the range $l_\perp/a\gg1$. Similarly, these resonances appear with finite heights because the integral equation is not Hermitian. For odd $l$, only the resonances corresponding to odd $n_d$ in \Eq{eq1-15} appear. For even $l$, only the resonances corresponding to even $n_d$ in \Eq{eq1-15} appear in $a_{n,l}^{n',l'}(k)$. 

These finite-energy scattering parameters introduced here play a role analogous to the effective scattering length at zero energy, but provide a much richer description of anisotropic scattering.

\subsection{Approximate Solutions at Weak Interactions}
In the range $l_\perp/|a|\gg1$ and away from the (very narrow) resonances, we can solve \Eq{2D chi n kz} by using the iterative method. The leading-order approximation to the solution of \Eq{2D chi n kz} at $a\to0$ is
\begin{align}
\chi_{n}(k_z,z)=-e^{ik_zz}\phi_n(z)\frac{a}{2\pi\sqrt ul_\perp^2}+O(a^2),
\label{eq1-20}
\end{align}
Substituting \Eq{eq1-20} into \Eq{2d-3d amp}, and then substituting the result into \Eq{sigma n n' 2D3D}, we find the leading-order expressions for for $\sigma_{n,n'}(\bm k)$ at small $a$:
\begin{align}
\notag&\sigma_{n,n'}(\bm k)=4\pi a^2\frac{k'}{k}\int_{-\infty}^{+\infty}dz\int_{-\infty}^{+\infty}dz'j_0[k'(z-z')]\\
&\times e^{ik_z(z-z')}\phi_{n'}(z)\phi_n(z)\phi_{n'}(z')\phi_n(z')+O(a^3),
\label{approximate sigma 2d}
\end{align}
We can similarly solve \Eq{chi n l 2D3D} in the range $l_\perp/|a|\gg1$ and away from the narrow resonances. We have
\begin{align}
\chi_{n,l}(k,z)=\xi_{n,l,1}(k,z)+\xi_{n,l,2}(k,z)+O(a^3),
\label{eq1-26}
\end{align}
where
\begin{align}
\xi_{n,l,1}(k,z)=-j_l(kz)\phi_n(z)\frac{a}{2\pi\sqrt ul_\perp^2},
\end{align}
and
\begin{align}
\notag&\xi_{n,l,2}(k,z)=-\int_{-\infty}^{+\infty}  dz'G_E(0,z,z;0,z',z')\xi_{n,l,1}(k,z')\\
&\hspace{3.3cm}\times\frac{a}{2\pi\sqrt ul_\perp^2}.
\end{align}
Substituting the above results into \Eq{2d-3d parameter}, we find the leading-order expressions for the real part and the imaginary part of $a_{n,l}^{n',l'}(k)$ at small $a$:
\begin{align}
\notag&{\rm Re}\Big[a_{n,l}^{n',l'}(k)\Big]=2(2l'+1)\pi\sqrt ul_\perp^2\int_{-\infty}^{+\infty}  dzj_{l'}(k'z)\\
&\hspace{2.5cm}\times\phi_{n'}(z)\xi_{n,l,1}(k,z)+O(a^2),
\label{Re a}
\end{align} 
\begin{align}
\notag&{\rm Im}\Big[a_{n,l}^{n',l'}(k)\Big]=2(2l'+1)\pi\sqrt ul_\perp^2\int_{-\infty}^{+\infty}dzj_{l'}(k'z)\\
&\hspace{2.5cm}\times\phi_{n'}(z){\rm Im}\big[\xi_{n,l,2}(k,z)\big]+O(a^3).
\label{Im a}
\end{align}

\Fig{fig1-3} shows the comparison between the numerical solutions and asymptotic solutions away from the resonances for the scattering parameters and cross sections. The top graphs show $a_{1,0}^{1,0}(k)$ and $a_{0,0}^{1,1}(k)$ for $\delta k\to0$ and thus $p\to 1$ [see \Eq{eq1-21}]. The bottom graphs show $\sigma_{0,0}(\bm k)$ and $\sigma_{0,1}(\bm k)$ for $p=1.1$. The numerical results are well-approximated by the asymptotic formulas in Eqs.~\eqref{Re a}, \eqref{Im a}, and \eqref{approximate sigma 2d}
in the range $l_\perp/|a|\gtrsim10$.

The asymptotic theory captures the numerical results over a surprisingly broad parameter regime. One can estimate scattering observables analytically without solving the full integral equations.

\subsection{Discussion}
The theories above establish the essential physics of finite-energy scattering in the 2D-3D geometry. While the confinement-induced resonances predicted by the zero-energy theory survive at finite collision energies, the scattering observables acquire a pronounced energy dependence that cannot be described solely by the effective scattering length. In particular, several resonances become substantially suppressed because the outgoing-wave Green’s function acquires an imaginary part, causing the integral equation to become non-Hermitian. Consequently, the divergent resonances of the zero-energy theory evolve into broadened resonances with finite peak heights. Furthermore, the finite-energy scattering parameters introduced in the present work provide a systematic characterization of anisotropic scattering beyond the zero-energy theory and establish a direct connection between the theoretical description and experimentally measurable scattering amplitudes and cross sections.

\section{1D-3D MIXTURE\label{sec:1D-3D}}
In this section, we assume that the $A$ atom is confined by the harmonic potential along the $x$ and the $y$ directions but is free to move along the $z$ axis (1D), while the $B$ atom is free to move in 3D, as shown in the right graph in \Fig{model}.
\subsection{Scattering Amplitude and Cross Section}
For the collision of the two atoms with energy $E$ in the frame in which the projection of the total momentum along the $z$ axis is zero, the two-body wave function may be written as $\Psi(\bm\rho_{A},\bm{\rho}_B,z_{AB})$, where $z_{AB}\equiv z_A-z_B$, $\rho_A\equiv(x_A,y_A)$, and $\rho_B\equiv(x_B,y_B)$. When the two-body distance $\sqrt{(\bm{\rho}_A-\bm{\rho}_B)^2+z_{AB}^2}>0$, $\Psi$ satisfies the Schr\"{o}dinger equation
\begin{align}
\widetilde{H}_0\Psi=E\Psi,
\label{eq2-1}
\end{align}
where
\begin{align}\label{H0tilde}
\widetilde{H}_0=-\frac{\hbar^2\nabla_{z_{AB}}^2}{2\mu}-\frac{\hbar^2\nabla_{\bm{\rho}_A}^2}{2M_A}-\frac{\hbar^2\nabla_{\bm{\rho}_B}^2}{2M_B}+\frac12M_A\omega^2\bm{\rho}_A^2
\end{align}
is the free Hamiltonian. When $\sqrt{(\bm{\rho}_A-\bm{\rho}_B)^2+z_{AB}^2}\to0$,
$\Psi$ satisfies the Bethe-Peierls boundary 
condition \cite{PhysRevLett.93.143201,PhysRevLett.103.153202}
\begin{align}
\notag&\Psi(\bm{\rho}_A,\bm{\rho}_B,z_{AB})\Big|_{\bm{\rho}_A-\bm{\rho}_B\to\bm{0};z_{AB}\to0}=\frac{(2\pi)^{\frac32}l_{\perp}^3u}{\sqrt{1+u}}\\
&\Bigg[\frac{1}{\sqrt{(\bm{\rho}_A-\bm{\rho}_B)^2+z_{AB}^2}}-\frac{1}{a}\Bigg]\chi\Big(\frac{M_A\bm{\rho}_A+M_B\bm{\rho}_B}{M_A+M_B}\Big).
\label{eq2-5}
\end{align}
Using the relation
\begin{align}
    \notag&(-\frac{\hbar^2\nabla_{z_{AB}}^2}{2\mu}-\frac{\hbar^2\nabla_{\bm{\rho}_A}^2}{2M_A}-\frac{\hbar^2\nabla_{\bm{\rho}_B}^2}{2M_B})\frac{1}{\sqrt{(\bm{\rho}_A-\bm{\rho}_B)^2+z_{AB}^2}}\\
    \notag&=\frac{2\pi\hbar^2}{\mu}\delta(z_{AB})\delta(\bm{\rho}_{A}-\bm{\rho}_B)\\
    &=2\pi(1+u)\hbar\omega l_\perp^2\delta(z_{AB})\delta(\bm{\rho}_{A}-\bm{\rho}_B),
\end{align}
we obtain
\begin{align}
    \notag&(\widetilde{H}_0-E)\Psi(\bm{\rho}_A,\bm{\rho}_B,z_{AB})\Big|_{\bm{\rho}_A-\bm{\rho}_B\to\bm{0};z_{AB}\to0}\\
    &=(2\pi)^{\frac{5}{2}}u\sqrt{1+u}l_\perp^5\hbar\omega\chi(\bm{\rho}_{A})\delta(z_{AB})\delta(\bm{\rho}_{A}-\bm{\rho}_B).
    \label{1d-delta}
\end{align}
From Eqs.~\eqref{eq2-1}, \eqref{H0tilde}, and \eqref{1d-delta}, we derive
\begin{align}
(\widetilde{H}_0-E)\Psi=(2\pi)^{\frac{5}{2}}u\sqrt{1+u}l_\perp^5\hbar\omega\chi(\bm{\rho}_{A})\delta(z_{AB})\delta(\bm{\rho}_{A}-\bm{\rho}_B)
  \label{1D3D Schrodinger with delta}
\end{align}
when $\sqrt{(\bm{\rho}_A-\bm{\rho}_B)^2+z_{AB}^2}\geq0$. The solution to \Eq{1D3D Schrodinger with delta} can be written as
\begin{align}
\Psi=\psi_0+\int G_E(\bm{\rho}_A,\bm{\rho}_B,z_{AB};\bm{\rho}',\bm{\rho}',0)\chi(\bm{\rho}')d^2{\rho}',
\label{eq2-2}
\end{align}
where $\psi_0\equiv\psi_0(\bm{\rho}_A,\bm{\rho}_B,z_{AB})$ represents the incident wave and satisfies the free Schr\"{o}dinger equation
\beq
\widetilde{H}_0\psi_0=E\psi_0,
\eeq
and $G_E(\bm\rho_A,\bm\rho_B,z_{AB};\bm\rho_A',\bm\rho_B',z_{AB}')$ is the retarded Green function satisfying
\begin{align}
&(\widetilde{H}_0-E)G_E(\bm\rho_A,\bm\rho_B,z_{AB};\bm\rho_A',\bm\rho_B',z_{AB}')=(2\pi)^{\frac{5}{2}}u\sqrt{1+u}\nonumber\\
&\times l_\perp^5\hbar\omega\delta(\bm\rho_A-\bm\rho_A')\delta(\bm\rho_B-\bm\rho_B')\delta(z_{AB}-z_{AB}').
\end{align}
If $E-{\hbar\omega}=\frac{\hbar^2q^2}{2M_B}\leq0$, $G_E(\bm{\rho}_A,\bm{\rho}_B,z_{AB};\bm{\rho}',\bm{\rho}',0)$ can be written as \cite{PhysRevLett.101.170401}
\begin{align}
\notag
&G_E = \int_0^{+\infty}d\tau\frac{e^{\tau}}{\tau^{\frac{3}{2}}\sinh\tau}
\exp\Big[
   \frac{uq^2l_\perp^2}{2}\tau
   -\frac{(\bm{\rho}_B-\bm{\rho}')^2}{2l_{\perp}^2u\tau} \\
&-\frac{(\bm{\rho}_A^2+\bm{\rho}'^2)\cosh\tau - 2\bm{\rho}_A\cdot\bm{\rho}'}{2l_{\perp}^2\sinh\tau}
   - \frac{z_{AB}^2}{2l_{\perp}^2(1+u)\tau}
\Big].
\label{eq2-4}
\end{align}
The right hand side of \Eq{eq2-4} can be analytically extended to $E>{\hbar\omega}$ by bypassing the branch points from above in the complex-$E$ plane, providing the correct formula for $G_E$ at these higher energies.

Requiring that the wave function in \Eq{eq2-2} satisfies \Eq{eq2-5}, we derive an integral equation for $\chi(\bm\rho)$:
\begin{align}
\notag&\frac{(2\pi)^{\frac32}l_{\perp}^3u}{a\sqrt{1+u}}\chi(\bm{\rho})+\lim_{\epsilon\to0^+}\int_{|\bm\rho'-\bm\rho|>\epsilon} \bigg[G_E(\bm{\rho},\bm{\rho},0;\bm{\rho}',\bm{\rho}',0)\chi(\bm{\rho}')
\\&-\frac{u\sqrt{2\pi u}l_{\perp}^3}{(1+u)^{\frac32}|\bm{\rho}-\bm{\rho}'|^3}\chi(\bm{\rho})\bigg]d^2\rho'=-\psi_0(\bm{\rho},\bm{\rho},0).
\label{chi rho integral equation}
\end{align}

To study the scattering cross section in the 1D-3D mixed dimensional system, we focus on the case in which the $A$ atom is in the energy eigenstate with radial quantum number $n$, angular quantum number $m$ [denoted as $(n,m)$], energy $\hbar\omega(2n+|m|+1)$, and normalized wave function 
\begin{align}
    \phi_{n,m}(\bm\rho)=R_{n,m}(\rho)e^{im\phi_\rho}
    \label{phi nm}
\end{align}
in the 2D harmonic potential before the scattering, where $\phi_\rho$ is the angle from the $+x$ axis to $\bm\rho\equiv(x,y)$
such that $x=\rho\cos\phi_\rho$, $y=\rho\sin\phi_\rho$,
\begin{align}
\notag&R_{n,m}(\rho)=\frac{\sqrt{(n+|m|)!}(\frac{\rho}{l_\perp})^{|m|}e^{-\rho^2/2l_\perp^2}}{|m|!\sqrt{n!\pi}l_\perp}\\
&\hspace{1.8cm}\times F(-n,|m|+1,\frac{\rho^2}{l_\perp^2})
\end{align}
is the radial part of the wave function, and $F(\alpha,\gamma,\xi)$ is Kummer's confluent hypergeometric function. We consider the incident wave function
\begin{align}
\psi_0(\bm\rho_A,\bm\rho_B,z_{AB})=e^{i\bm{k}\cdot\widetilde{\bm{r}}_B}\phi_{n,m}(\bm{\rho}_A)
\label{psi0 1D3D}
\end{align}
with energy
\begin{align}\label{E 1D3D}
E=\frac{\hbar^2k^2}{2M_B}+(2n+|m|+1)\hbar\omega,
\end{align}
where $\bm k$ denotes the relative incident wave vector in the rescaled coordinate $\widetilde{\bm{r}}_B=(\bm{\rho}_B,-\sqrt{\frac{u}{1+u}}z_{AB})$. Substituting \Eq{psi0 1D3D} into \Eq{chi rho integral equation}, we get $\chi(\bm\rho)=\chi_{n,m}(\bm k_\perp,\bm\rho)$, where $\bm k_\perp$ is the projection of $\bm k$ onto the $xy$ plane, and $\chi_{n,m}(\bm k_\perp,\bm\rho)$ satisfies the integral equation
\begin{align}
\notag&\lim_{\epsilon\to0^+}\int_{|\bm\rho'-\bm\rho|>\epsilon} \bigg[G_E(\bm{\rho},\bm{\rho},0;\bm{\rho}',\bm{\rho}',0)\chi_{n,m}(\bm k_\perp,\bm\rho')\\
\notag&-\frac{u\sqrt{2\pi u}l_{\perp}^3}{(1+u)^{\frac32}|\bm{\rho}-\bm{\rho}'|^3}\chi_{n,m}(\bm k_\perp,\bm\rho)\bigg]d^2\rho'\\
&+\frac{(2\pi)^{\frac32}l_{\perp}^3u}{a\sqrt{1+u}}\chi_{n,m}(\bm k_\perp,\bm\rho)=-e^{i\bm{k}_\perp\cdot\bm\rho}\phi_{n,m}(\bm{\rho}).
\label{chi nm rho integral equation}
\end{align}

We can make the expansion
\begin{align}
\notag&e^{i\bm{k}_\perp\cdot\bm{\rho}}\phi_{n,m}(\bm{\rho})
=\sum_{m'=-\infty}^{+\infty}i^{m'} J_{m'}(k_\perp\rho)e^{i(m+m')(\phi_\rho-\phi_0)}\\
&\hspace{3.7cm}\times R_{n,m}(\rho)e^{im\phi_0},
\label{eq2-9}
\end{align}
where $J_{m'}(\xi)$ is the Bessel function of the first kind, $\phi_0$ represents the direction of $\bm{k}_\perp$ such that $k_{x}=k_\perp\cos\phi_0$, $k_{y}=k_\perp\sin\phi_0$. 

$\chi_{n,m}(\bm k_\perp,\bm{\rho})$ can be expanded as
\begin{align}
\chi_{n,m}(\bm k_\perp,\bm{\rho})=\sum_{m'=-\infty}^{+\infty}\chi_{n,m}^{m'}(k_\perp,\rho)e^{im'(\phi_\rho-\phi_0)}e^{im\phi_0}.
\label{eq2-10}
\end{align}
Substituting Eqs.~\eqref{eq2-9} and \eqref{eq2-10} into \Eq{chi nm rho integral equation}, we derive an integral equation for $\chi_{n,m}^{m'}(k_\perp,\rho)$:
\begin{align}
\notag&\frac{(2\pi)^{\frac32}l_{\perp}^3u}{a\sqrt{1+u}}\chi_{n,m}^{m'}(k_\perp,\rho)+P\int_0^{+\infty}\rho'd\rho'\bigg[\mathcal G_{m'}(\rho,\rho')\\
\notag&\times\chi_{n,m}^{m'}(k_\perp,\rho')-\frac{4u\sqrt{2\pi u}l_\perp^3}{(1+u)^{\frac32}(\rho-\rho')^2(\rho+\rho')}E\Big(\frac{4\rho\rho'}{(\rho+\rho')^2}\Big)\\
&\times\chi_{n,m}^{m'}(k_\perp,\rho)\bigg]=-\psi_{n,m}^{m'}(\rho),
\label{eq2-11}
\end{align}
where $E(\rho)=\int_0^1\sqrt{\frac{1-\rho y^2}{1-y^2}}dy$ is the complete elliptic integral of the second kind, and
\begin{align}
    \psi_{n,m}^{m'}(\rho)=i^{m'-m}J_{m'-m}(k_\perp\rho)R_{n,m}(\rho).
\end{align}
If $E-{\hbar\omega}=\frac{\hbar^2q^2}{2M_B}\leq0$, 
\begin{align}
\notag&\mathcal G_m(\rho,\rho')=2\pi\int_0^{+\infty}d\tau\frac{e^{\tau}}{\tau^{\frac{3}{2}}\sinh\tau}\exp\bigg[ \frac{uq^2l_\perp^2}{2}\tau-\frac{\rho^2+\rho'^2}{2l_{\perp}^2u\tau} \\
&-\frac{(\rho^2+\rho'^2)\cosh\tau}{2l_{\perp}^2\sinh\tau} \bigg] I_m\bigg[\frac{\rho\rho'}{l_{\perp}^2}\Big(\frac1{\sinh\tau}+\frac1{u\tau}\Big)\bigg],
\label{eq2-13}
\end{align}
where $I_m(\xi)$ is the Bessel function
of the second kind. The right hand side of \Eq{eq2-13} can be analytically extended to $E>\hbar\omega$ by by bypassing the branch points from above in the complex-$E$ plane, providing the correct formula for $\mathcal G_m$ at these higher energies.

The $A$ atom may be in the energy eigenstate $(n',m')$ in the 2D harmonic potential after scattering. At $\widetilde{r}_B\equiv|\widetilde{\bm{r}}_B|\gg l_\perp$, $\Psi$ can be expanded as 
\begin{align}
    \Psi=\psi_0+\sum_{n',m'}f_{n,m}^{n',m'}(\bm{k},\bm{k}')\phi_{n',m'}(\bm{\rho}_A)\frac{e^{ik'\widetilde{r}_B}}{\widetilde{r}_B}+O(\widetilde{r}_B^{-1}),
\end{align}
where
\begin{align}
\notag&f_{n,m}^{n',m'}(\bm{k},\bm{k}')=\sqrt{8\pi^3 u}l_{\perp}^3\int e^{-i\bm{k}'_{\perp}\cdot\bm{\rho}}\phi_{n',m'}^*(\bm{\rho})\\
&\hspace{4.2cm}\times\chi_{n,m}(\bm k_\perp,\bm{\rho})d^2{\rho}\label{amplitude 1D3D}
\end{align}
is the scattering amplitude,
the direction of $\bm{k}'$ is the same as the direction of $\widetilde{\bm{r}}_B$, the magnitude of $\bm{k}'$ is determined by the energy conservation:
\begin{equation}\label{E 1D3D'}
E=\frac{\hbar^2k'^2}{2M_B}+(2n'+|m'|+1)\hbar\omega,
\end{equation}
and $\bm k_\perp'$ is the projection of $\bm k'$ onto the $xy$ plane. For a real scattering process, $k'>0$. So according to Eqs. ~\eqref{E 1D3D} and ~\eqref{E 1D3D'}, we need $\frac{\hbar^2k^2}{2M_B}>(2n'+|m'|-2n-|m|)\hbar\omega$.

$f_{n,m}^{n',m'}(\bm{k},\bm{k}')$ can be expanded as
\begin{align}
f_{n,m}^{n',m'}(\bm{k},\bm{k}')=\sqrt{32\pi^5 u}l_{\perp}^3\sum_{s=-\infty}^{+\infty}e^{is(\phi'-\phi_0)}f_{n,m,s}^{n',m'}(k_\perp,k'_{\perp}),
\end{align}
where $\phi'$ represents the direction of $\bm{k}_\perp'$ such that $k_{x}'=k_\perp'\cos\phi'$, $k_{y}'=k_\perp'\sin\phi'$, and
\begin{align}
\notag&f_{n,m,s}^{n',m'}(k_\perp,k_{\perp}')=(-i)^se^{im\phi_0}\int_0^{+\infty}\chi_{n,m}^{s+m'}(k_\perp,\rho)R_{n',m'}(\rho)\\
&\hspace{5cm}\times J_s(k_{\perp}'\rho)\rho d\rho.
\label{f_s}
\end{align}
$\chi_{n,m}^{s+m'}(k_\perp,\rho)$ satisfies an integral equation:
\begin{align}
\notag&\frac{(2\pi)^{\frac32}l_{\perp}^3u}{a\sqrt{1+u}}\chi_{n,m}^{s+m'}(k_\perp,\rho)+P\int_0^{+\infty}\rho'd\rho'\bigg[\mathcal G_{s+m'}(\rho,\rho')\\
\notag&\times\chi_{n,m}^{s+m'}(k_\perp,\rho')-\frac{4u\sqrt{2\pi u}l_\perp^3}{(1+u)^{\frac32}(\rho-\rho')^2(\rho+\rho')}E\Big(\frac{4\rho\rho'}{(\rho+\rho')^2}\Big)\\
&\times\chi_{n,m}^{s+m'}(k_\perp,\rho)\bigg]=-i^{s+m'-m}J_{s+m'-m}(k_\perp\rho)R_{n,m}(\rho).
\label{1d chi}
\end{align}
We can show that the scattering amplitude satisfies a
time reversal symmetry:
\begin{align}
    f_{n,m,s}^{n',m'}(k_\perp,k_{\perp}')=(-1)^{m'-m}f_{n',m',s+m'-m}^{n,m}({k}_{\perp}',{k_\perp}).
    \label{TR symmetry 1D3D}
\end{align}
To prove \Eq{TR symmetry 1D3D}, we first swap $(n,m)$ and $(n',m')$, swap $k_\perp$ and $k_\perp'$, and change $s$ to $s+m'-m$ in \Eq{f_s} to obtain
\begin{align}
\notag&f_{n',m',s+m'-m}^{n,m}({k}_{\perp}',{k_\perp})=(-i)^{s+m'-m}\\
&\times\int_0^{+\infty}\chi_{n',m'}^{s+m'}(k_\perp',\rho)R_{n,m}(\rho)J_{s+m'-m}(k_{\perp}\rho)\rho d\rho,
\label{f_s'}
\end{align}
where $\chi_{n',m'}^{s+m'}(k_\perp',\rho)$ satisfies the following integral equation:
\begin{align}
\notag&\frac{(2\pi)^{\frac32}l_{\perp}^3u}{a\sqrt{1+u}}\chi_{n',m'}^{s+m'}(k_\perp',\rho)+P\int_0^{+\infty}\rho'd\rho'\bigg[\mathcal G_{s+m'}(\rho,\rho')\\
\notag&\times\chi_{n',m'}^{s+m'}(k_\perp',\rho')-\frac{4u\sqrt{2\pi u}l_\perp^3}{(1+u)^{\frac32}(\rho-\rho')^2(\rho+\rho')}E\Big(\frac{4\rho\rho'}{(\rho+\rho')^2}\Big)\\
&\times\chi_{n',m'}^{s+m'}(k_\perp',\rho)\bigg]=-i^{s}J_{s}(k_\perp'\rho)R_{n',m'}(\rho).
\label{1d chi'}
\end{align}
Multiplying \Eq{1d chi} by $(-1)^s(2\pi)^{\frac32}l_{\perp}^3u\chi_{n',m'}^{s+m'}(k_\perp',\rho)/(a\sqrt{1+u})$ and integrating over $\rho d\rho$, multiplying \Eq{1d chi'} by $(-1)^s(2\pi)^{\frac32}l_{\perp}^3u\chi_{n,m}^{s+m'}(k_\perp,\rho)/(a\sqrt{1+u})$ and integrating over $\rho d\rho$, substracting the two resultant equations, and using the relation
\begin{align}
    \mathcal{G}_{s+m'}(\rho,\rho')=\mathcal{G}_{s+m'}(\rho',\rho),
\end{align}
we get $(-1)^{m'-m}f_{n',m',s+m'-m}^{n,m}({k}_{\perp}',{k_\perp})-f_{n,m,s}^{n',m'}(k_\perp,k_{\perp}')=0$.

The scattering cross section for the process in which the $A$ atom is in the state $(n,m)$ $[(n',m')]$ in the 2D harmonic potential before (after) the scattering is
\begin{align}
\notag&\sigma_{n,m}^{n',m'}(\bm k)
=\int_0^{2\pi}d\phi'\int_0^\pi\sin\theta'd\theta'\Big|f_{n,m}^{n',m'}(\bm{k},\bm{k}')\Big|^2\\
\notag&=64\pi^6ul_\perp^6\frac{k'}{k}\sum_{s=-\infty}^{+\infty}\int_0^\pi\sin\theta'd\theta'\Big|f_{n,m,s}^{n',m'}(k_\perp,k_{\perp}')\Big|^2\\
&=64\pi^6ul_\perp^6\frac{k'}{k}\sum_{s=-\infty}^{+\infty}\sigma_{n,m,s}^{n',m'}(\bm k),
\label{eq53}
\end{align}
where $(\theta',\phi')$ represents the direction of $\bm k'$ such that $k_x'=k'\sin\theta'\cos\phi'$,
$k_y'=k'\sin\theta'\sin\phi'$, $k_z'=k'\cos\theta'$, and
\begin{align}
&\notag\sigma_{n,m,s}^{n',m'}(\bm k)=\int_0^\pi\sin\theta'd\theta'\Big|f_{n,m,s}^{n',m'}(k_\perp,k_{\perp}')\Big|^2\\
\notag=&\frac{2(k'^2\rho\rho')^s}{(2s+1)!}\int_0^{+\infty}\rho d\rho\,\chi_{n,m}^{s+m'}(k_\perp,\rho)R_{n',m'}(\rho)\\
\notag&\times\int_0^{+\infty}\rho'd\rho'\,\chi_{n,m}^{s+m'*}(k_\perp,\rho')R_{n',m'}(\rho')\\
&\times F_{1:1;1}^{1:0;0}
\Bigg[\begin{aligned}
    s+1\hspace{0.1cm}:&\hspace{0.25cm}-\hspace{0.25cm};\hspace{0.25cm}-\hspace{0.25cm};\\s+\frac{3}{2}:&1+s;1+s;
\end{aligned}-\frac{k'^2\rho^2}{4},-\frac{k'^2\rho'^2}{4}\Bigg].
\end{align}
$F_{G:C;D}^{H:A;B}\Bigg[\begin{aligned}(h_H):(a_A);(b_B);\\(g_G):(c_C);(d_D);\end{aligned}x,y\Bigg]$ is the Kamp\'{e} de F\'{e}riet function \cite{kampe1921fonctions,choi2021generalized}:
\begin{align}
    \notag&F_{G:C;D}^{H:A;B}\Bigg[\begin{aligned}(h_H):(a_A);(b_B);\\(g_G):(c_C);(d_D);\end{aligned}x,y\Bigg]\\
    =&\sum_{m=0}^{+\infty}\sum_{n=0}^{+\infty}\frac{((h_H))_{m+n}((a_A))_m((b_B))_n}{((g_G))_{m+n}((c_C))_m((d_D))_n}\frac{x^m}{m!}\frac{y^n}{n!},
\end{align}
where $(h_H)$ denotes the sequence of parameters $(h_1, h_2, ..., h_H)$ and $((h_H))_n$ is defined as the following product of Pochhammer symbols \cite{kampe1921fonctions,choi2021generalized}:
\begin{align}
\left(\left(h_H\right)\right)_n:=\left(h_1\right)_n\left(h_2\right)_n\cdots\left(h_H\right)_n\quad(n\in\mathbb{N}_0).
\end{align}

If $(n,m)=(0,0)$ $[(n',m')=(0,0)]$, the $A$ atom is in the ground state of the harmonic oscillator potential before (after) the scattering. $\sigma_{n,m}^{n,m}$ is the elastic scattering cross section, and $\sigma_{n,m}^{n',m'}$ for $(n',m')\neq(n,m)$ is the inelastic cross section.

Similar to the 2D-3D case, we generalize the asymptotic scattering state to arbitrary collision energies. Unlike the 2D-3D case, the atom $A$ now occupies the eigenstates of a two-dimensional harmonic oscillator, which are characterized by both a radial quantum number $n$ and an angular quantum number $m$. Consequently, the scattering process acquires an additional angular-momentum structure absent from the 2D-3D system. The angular quantum number $m$ becomes an essential degree of freedom in determining the finite-energy scattering properties.
\begin{figure*}[t]
    \centering
    \begin{minipage}[t]{0.325\textwidth}
        \includegraphics[width=\linewidth]{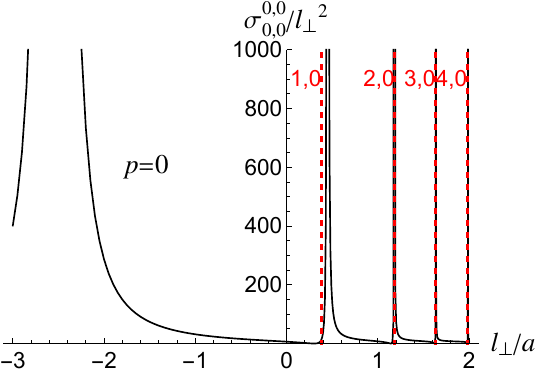}
    \end{minipage}
    \hfill
    \begin{minipage}[t]{0.325\textwidth}
        \includegraphics[width=\linewidth]{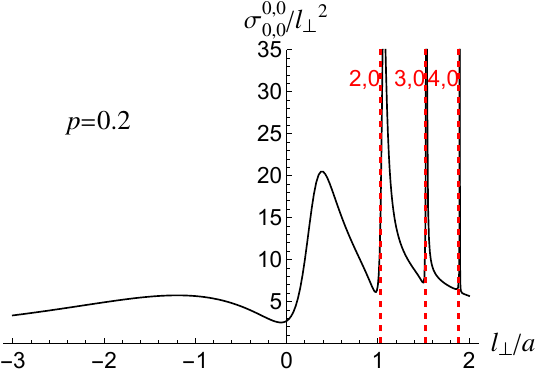}
    \end{minipage}
    \hfill\begin{minipage}[t]{0.325\textwidth}
        \includegraphics[width=\linewidth]{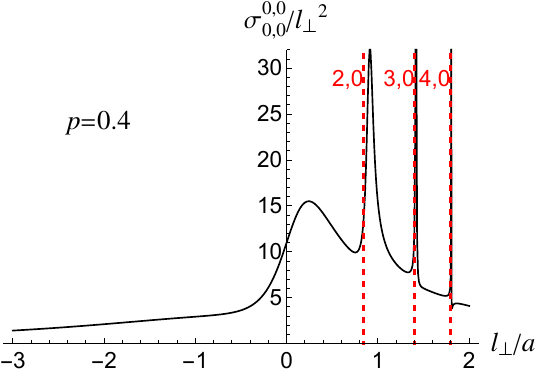}
    \end{minipage}
    \hfill
    \begin{minipage}[t]{0.325\textwidth}
        \includegraphics[width=\linewidth]{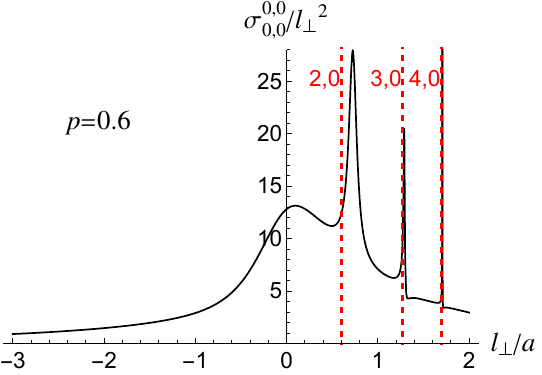}
    \end{minipage}
    \hfill
    \begin{minipage}[t]{0.325\textwidth}
        \includegraphics[width=\linewidth]{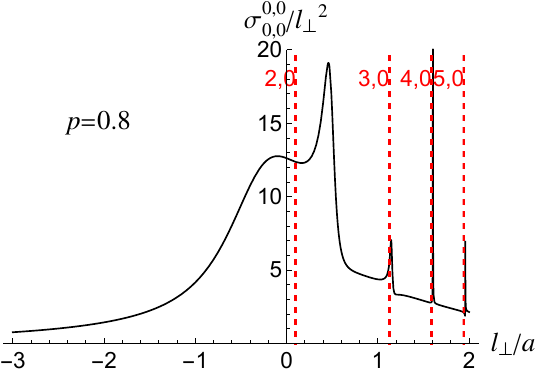}
    \end{minipage}
    \hfill
    \begin{minipage}[t]{0.325\textwidth}
        \includegraphics[width=\linewidth]{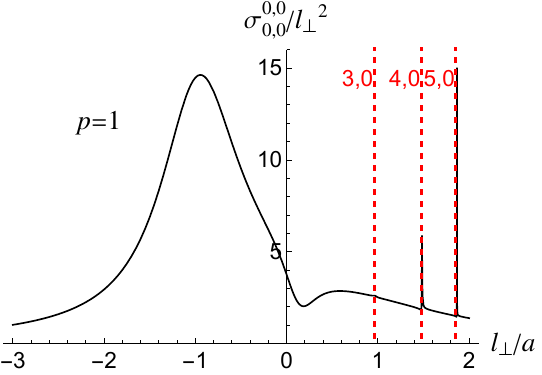}
    \end{minipage}
    \hfill
    \begin{minipage}[t]{0.325\textwidth}
        \includegraphics[width=\linewidth]{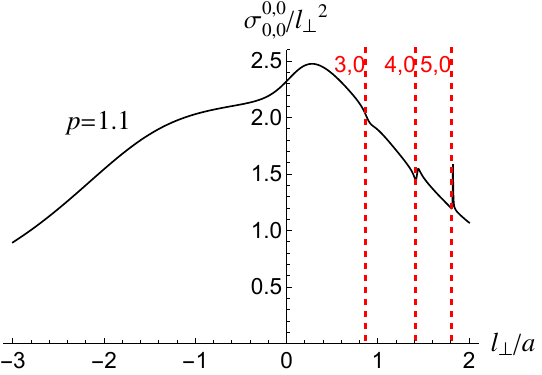}
    \end{minipage}
    \hfill
    \begin{minipage}[t]{0.325\textwidth}
        \includegraphics[width=\linewidth]{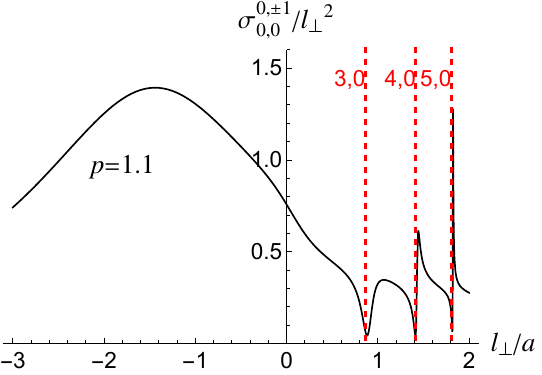}
    \end{minipage}
    \hfill
    \begin{minipage}[t]{0.325\textwidth}
        \includegraphics[width=\linewidth]{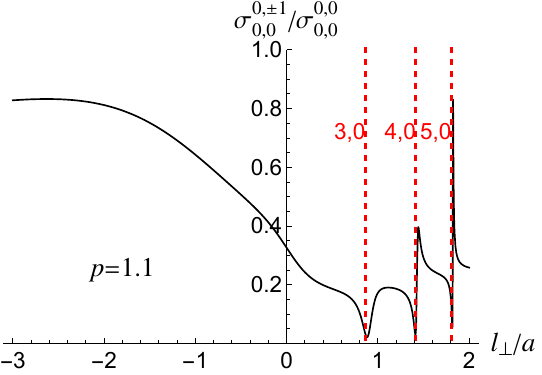}
    \end{minipage}
    \caption{The elastic scattering cross section $\sigma_{0,0}^{0,0}$ for $p=0,0.2,0.4,0.6,0.8,1,1.1$, the inelastic scattering cross section $\sigma_{0,0}^{0,\pm1}$ for $p=1.1$, and the ratio $\sigma_{0,0}^{0,\pm1}/\sigma_{0,0}^{0,0}$ for $p=1.1$ in the 1D-3D mixed dimensional system. $p$ is defined in \Eq{1d parameter}. In all the graphs we assume that the incident wave vector $\bm{k}$ is along the $z$ axis and the mass ratio is $u=0.15$. The red dashed lines represent the approximate values for the positions of resonances according to \Eq{eq2-22}. The red numbers at the top of each red dashed line represent the values of the quantum numbers $(n_d,m_d)$ in \Eq{eq2-22}.}
    \label{fig2-1}
\end{figure*}

\begin{figure*}[t]
    \centering        \includegraphics[width=\linewidth]{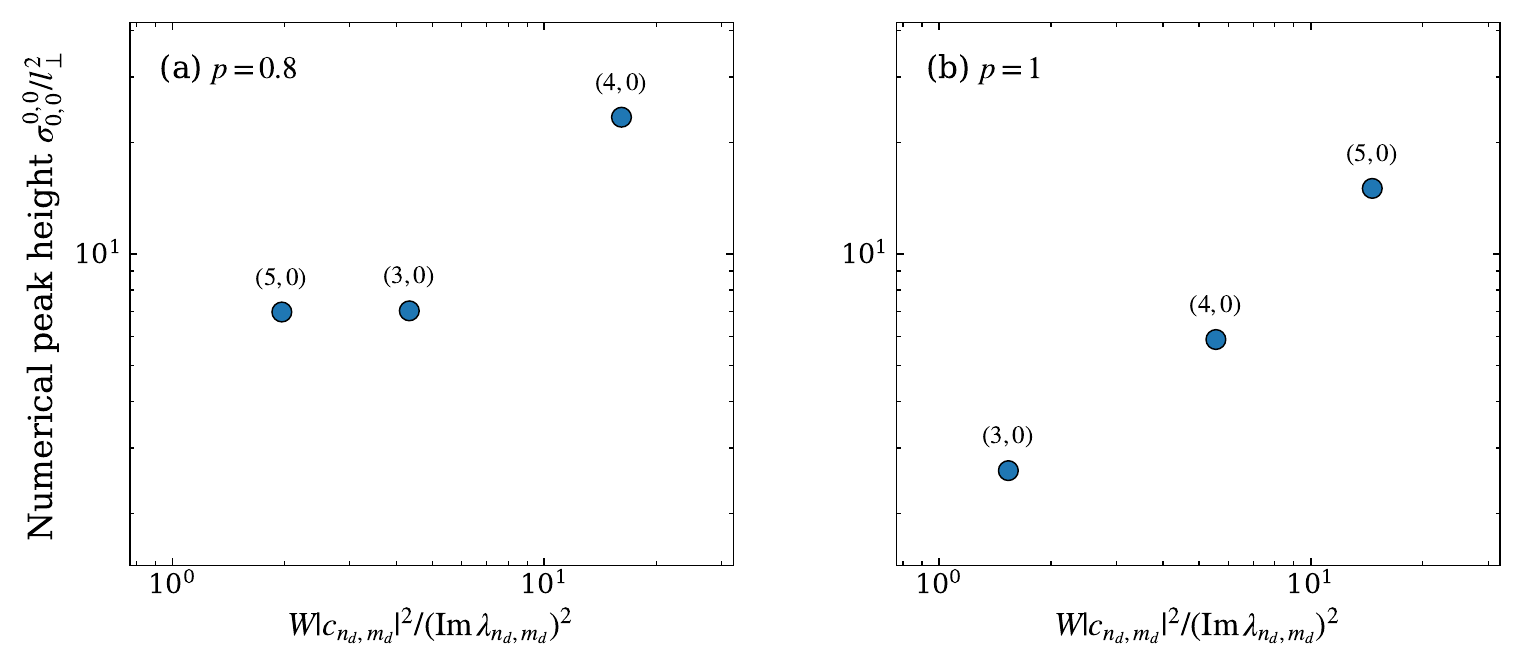}
    \caption{Correlation between the numerically calculated resonance peak height $\sigma_{0,0}^{0,0}/l_\perp^2$ and the resonant-mode contribution $W_{n,m}^{n',m'}|c_{n_d,m_d}|^2/(\mathrm{Im}\lambda_{n_d,m_d})^2$ for (a) $p=0.8$ and (b) $p=1.0$. Each point corresponds to the height of the $(n_d,m_d)$ resonance. The overall positive correlation demonstrates that the different heights of the finite-energy resonance strengths are largely governed by the weighted projection strength $W_{n,m}^{n',m'}|c_{n_d,m_d}|^2$ and $\mathrm{Im}\lambda_{n_d,m_d}$, as shown in \Eq{sigma_resonance 1d}.}
    \label{1d-resonance}
\end{figure*}

\subsection{Resonances}
Similar to \Eq{eq1-13}, we define a dimensionless parameter
\begin{align}
    p=\hbar^2k^2/(2M_B\hbar\omega).
    \label{1d parameter}
\end{align}
We numerically solve \Eq{eq2-11} to determine $\chi_{n,m}^{m'}(k_\perp,\rho)$, and then use Eqs.~\eqref{f_s} and \eqref{eq53} to compute the scattering cross sections for various energies and various interaction strengths, assuming that $\bm{k}$ is along the $z$ direction and that $(n,m)=(0,0)$, and plot our results in \Fig{fig2-1}. The inelastic scattering cross sections $\sigma_{0,0}^{0,1}(\bm k)$ and $\sigma_{0,0}^{0,-1}(\bm k)$ are equal because $|f_{0,0}^{0,1}(\bm k,\bm k')|=|f_{0,0}^{0,-1}(\bm k,\bm k')|$. These cross sections contain a series of resonances as we vary $l_\perp/a$. For $a>0$, the $A$ atom and the $B$ atom can form a weakly bound dimer with internal energy $E_d$ shown in \Eq{eq1-14} in free space. We find that the resonance positions are approximately determined by \cite{PhysRevA.82.062713}
\begin{align}
    E=(2n_d+|m_d|+1)\sqrt{\frac{M_A}{M_A+M_B}}\hbar\omega+E_d,
\end{align}
which leads to
\begin{align}
\frac{l_\perp}{a}&=\bigg\{\frac2{1+u}\bigg[(2n_d+|m_d|+1)\sqrt{\frac{u}{1+u}}\nonumber\\
&\quad\quad-p-2n-|m|-1\bigg]\bigg\}^{1/2},
\label{eq2-22}
\end{align}
where $n_d$ and $m_d$ represent the radial and the angular quantum numbers for the energy eigenstate of the $AB$ molecule (weakly bound dimer) in the harmonic potential, respectively. The resonance positions are well described by \Eq{eq2-22} at $l_\perp/a\gg1$. Similar to the 2D-3D case, when $l_\perp/a$ is small positive or negative, \Eq{eq2-22} is no longer valid. For example, in \Fig{fig2-1}, an additional resonance appears at $l_\perp/a=-2.54$ in the $p=0$ case. Another example lies in the $p=0.8$ case, where a resonance appears at $l_\perp/a=0.46$, while \Eq{eq2-22} predicts that the resonance position of $(n_d,m_d)=(2,0)$ is at $l_\perp/a=0.10$.

In \Fig{fig2-1}, only the $m_d=0$ resonances appear because the incident wave vector $\bm k$ is along the $z$ axis. For a general incident direction, additional resonances associated with nonzero $m_d$ become accessible.

The integral kernel of the integral equation \Eq{eq2-11} remains symmetric but is no longer Hermitian at finite energies ($p>0$), so that the resonances acquire finite heights. Some of them are strongly surpressed, such as the (3,0) peak in the $p=1$ case. 

To further understand different heights of the finite-energy resonances at $l_\perp/a\gg1$, we expand $\chi_{n,m}^{m'}(k_\perp,\rho)$ in terms of the eigenfunctions of the integration kernel. Let the eigenvalues and eigenfunctions of the integration kernel in \Eq{eq2-10} be $\lambda_{n_d,m_d}$ and $\Phi_{n_d,m_d}(\rho)$ respectively, where $n_d=0,1,2,\dots$ and $|m_d|=0,1,2,\dots n_d$. For $n_d\gg1$, $\Phi_{n_d,m_d}(\rho)$ is approximately equal to the energy eigenfunction of the $AB$ dimer in the harmonic oscillator potential:
\begin{align}
    \notag&\Phi_{n,m}(\rho)=\frac{\sqrt{(n+|m|)!(1+u)}}{|m|!\sqrt{n!\pi u}l_\perp}\bigg(\Big(\frac{1+u}{u}\Big)^{1/4}\frac{\rho}{l_\perp}\bigg)^{|m|}\\
&\times F\bigg(-n,|m|+1,\sqrt{\frac{1+u}{u}}\frac{\rho^2}{l_\perp^2}\bigg)\exp\bigg(-\sqrt{\frac{1+u}{u}}\frac{\rho^2}{2l_\perp^2}\bigg)
\end{align}
The resonance occurs when
\begin{align}
    \mathrm{Re}\lambda_{n_d,m_d}+\frac{(2\pi)^{\frac32}l_{\perp}^3u}{a\sqrt{1+u}}=0.
\end{align}
At this resonance, $\chi_{n,m}^{m'}(k_\perp,\rho)$ can be decomposed as 
\begin{align}
    \chi_{n,m}^{m'}(k_\perp,\rho)=\frac{ic_{n_d,m_d}}{\mathrm{Im}\lambda_{n_d,m_d}}\Phi_{n_d,m_d}(\rho)+\eta_{n,m}^{m'}(k_\perp,\rho),
\end{align}
where $\eta_{n,m}^{m'}(k_\perp,\rho)$  is a linear combination of the other eigenfunctions of the integration kernel. The conservation of angular momentum requires that
\begin{align}
    m'=m_d.
\end{align}
$c_{n_d,m_d}$ characterizes the projection of the incident wave onto $\Phi_{n_d,m_d}(\rho)$:
\begin{align}
    c_{n_d,m_d}=\int_{0}^{+\infty}2\pi\rho d\rho\Phi_{n_d,m_d}(\rho)\psi_{n,m}^{m'}(\rho).
\end{align}
The scattering amplitude at the $(n_d,m_d)$ resonance is
\begin{align}
f_{n,m,s}^{n',m'}(k_\perp,k_{\perp}')=\frac{ic_{n_d,m'+s}}{\mathrm{Im}\lambda_{n_d,m'+s}}g_{n',m'}^{n_d,m'+s}(k_\perp'),
\end{align}
where
\begin{align}
    \notag&g_{n',m'}^{n_d,m'+s}(k_\perp')=(-i)^se^{im\phi_0}\int_0^{+\infty}\Phi_{n_d,m'+s}(\rho)J_s(k_{\perp}'\rho)\\
    &\hspace{4.8cm}\times R_{n',m'}(\rho)\rho d\rho.
\end{align}
The corresponding scattering cross section is
\begin{align}
    \sigma_{n,m}^{n',m'}(\bm k)=\frac{|c_{n_d,m_d}|^2W_{n,m}^{n',m'}(\bm k,n_d,m_d)}{(\mathrm{Im}\lambda_{n_d,m_d})^2}+s_{n,m}^{n',m'}(\bm k,n_d,m_d),
    \label{sigma_resonance 1d}
\end{align}
where
\begin{align}
    \notag&W_{n,m}^{n',m'}(\bm k,n_d,m_d)=\sum_{s=-\infty}^{+\infty}64\pi^6ul_\perp^6\frac{k'}{k}\\
    &\hspace{4cm}\times\int_0^\pi\sin\theta'd\theta'\Big|g_{n',m'}^{n_d,m'+s}(k_\perp')\Big|^2
\end{align}
is the contribution from $\Phi_{n_d,m_d}(\rho)$, and $s_{n,m}^{n',m'}(\bm k,n_d,m_d)$ is the contribution from other eigenfunctions. \Eq{sigma_resonance 1d} therefore shows that the resonant contribution is governed by the weighted projection strength $W_{n,m}^{n',m'}|c_{n_d,m_d}|^2$ and the imaginary part of the corresponding eigenvalue $\mathrm{Im}\lambda_{n_d,m_d}$.

\Fig{1d-resonance} shows the correlation between the numerically calculated resonance peak height $\sigma_{0,0}^{0,0}/l_\perp^2$ and the resonant-mode contribution $W_{n,m}^{n',m'}|c_{n_d,m_d}|^2/(\mathrm{Im}\lambda_{n_d,m_d})^2$ for (a) $p=0.8$ and (b) $p=1.0$. Each point corresponds to the height of the $(n_d,m_d)$ resonance. Resonances with larger $W_{n,m}^{n',m'}|c_{n_d,m_d}|^2$ and smaller $\mathrm{Im}\lambda_{n_d,m_d}$ generally exhibit larger numerical peak heights. Conversely, resonances with smaller weighted projection strengths and larger imaginary parts tend to be suppressed. In particular, the $(n_d,m_d)=(3,0)$ resonance for $p=1$ is characterized by relatively large $\mathrm{Im}\lambda_{n_d,m_d}$. This resonance is strongly suppressed and appears only as a very weak peak in \Fig{fig2-1}.

Unlike the 2D-3D mixture where the resonance sequence is indexed only by the harmonic quantum number $n_d$, the resonance spectrum in the 1D-3D geometry is classified by both $n_d$ and $m_d$, giving rise to a much richer resonance structure.
\begin{figure*}[t]
    \centering
    \begin{minipage}[t]{0.48\textwidth}
        \includegraphics[width=\linewidth]{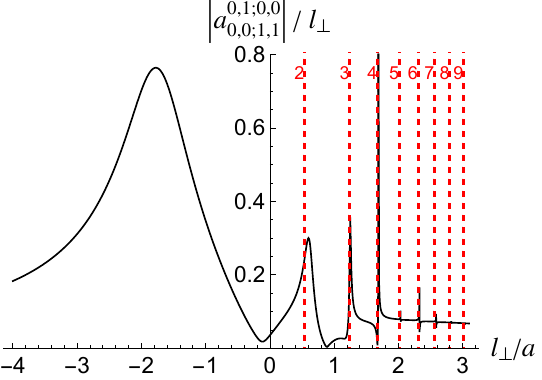}
    \end{minipage}
    \hfill
    \begin{minipage}[t]{0.48\textwidth}
        \includegraphics[width=\linewidth]{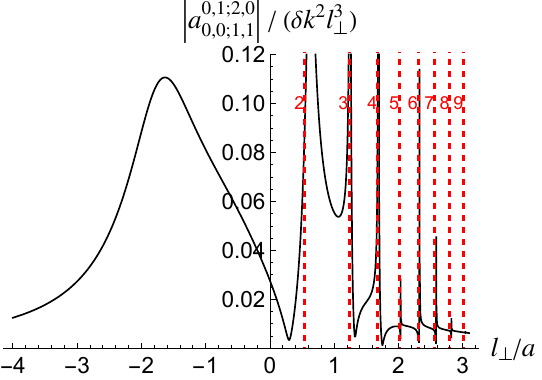}
    \end{minipage}
    \hfill
    \begin{minipage}[t]{0.48\textwidth}
        \includegraphics[width=\linewidth]{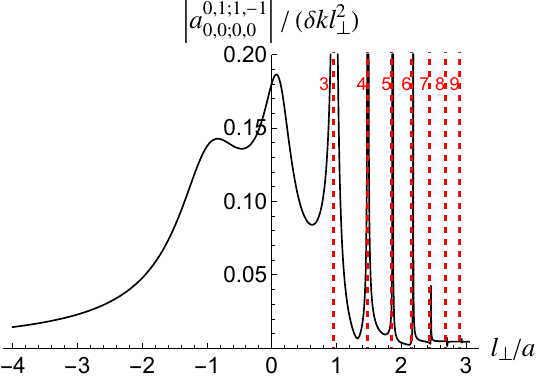}
    \end{minipage}
    \hfill
    \begin{minipage}[t]{0.48\textwidth}
        \includegraphics[width=\linewidth]{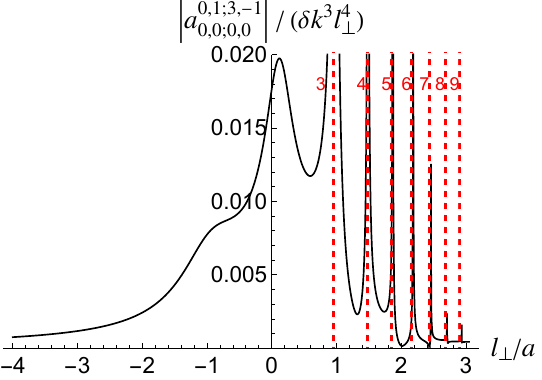}
    \end{minipage}
    \caption{The scattering parameters $a_{0,0;1,1}^{0,1;0,0}$, $a_{0,0;1,1}^{0,1;2,0}$, $a_{0,0;0,0}^{0,1;1,-1}$, $a_{0,0;0,0}^{0,1;3,-1}$ in 1D-3D mixed dimensional system. The initial kinetic energy is set as \Eq{p->1 1d} $(p\approx1)$. The mass ratio is chosen to be $u=0.15$. The red dashed lines represent the approximate resonance positions come from \Eq{eq2-22}. The red number at the top of each red dashed line represents the value of the quantum number $n_d$ in \Eq{eq2-22} ($m_d=m=0$ in these results).}
    \label{fig2-2}
\end{figure*}
\begin{figure*}[t]
    \centering
    \begin{minipage}[t]{0.49\textwidth}
        \includegraphics[width=\linewidth]{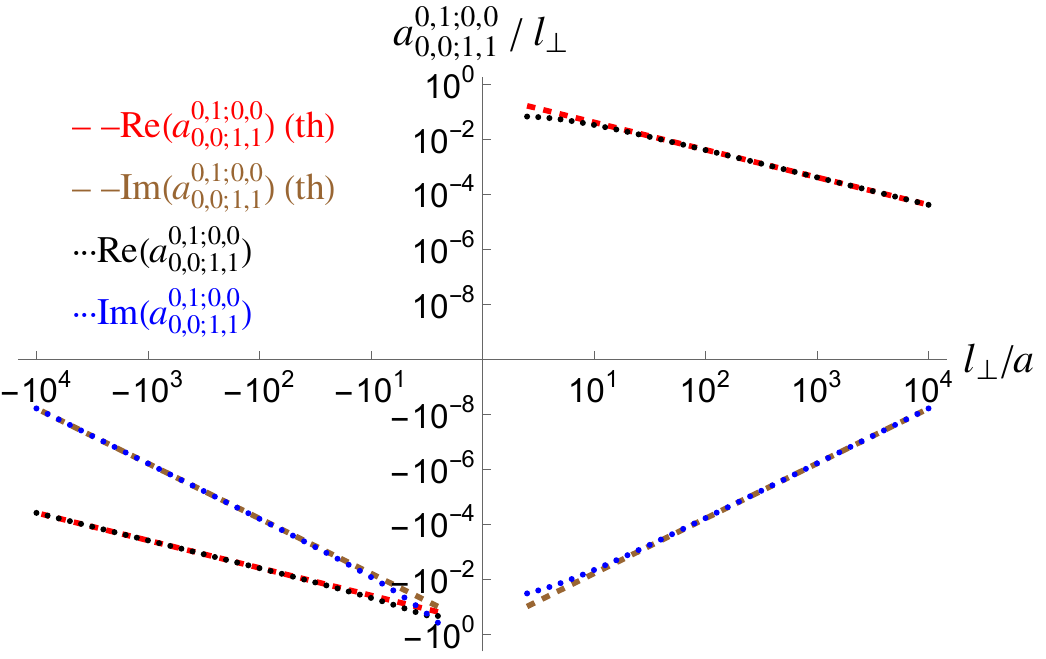}
    \end{minipage}
    \hfill
    \begin{minipage}[t]{0.49\textwidth}
        \includegraphics[width=\linewidth]{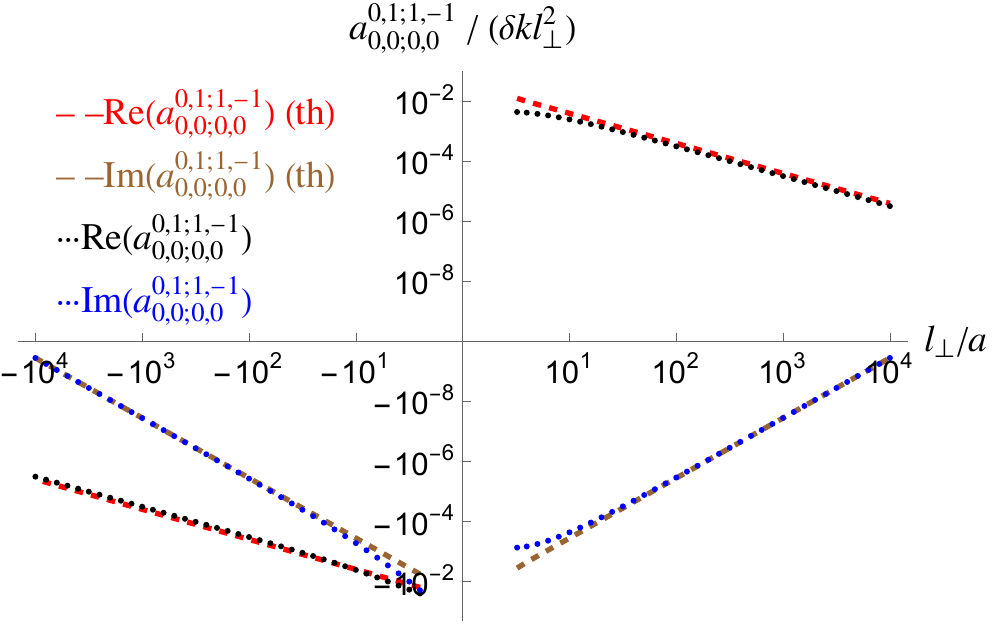}
    \end{minipage}
    \begin{minipage}[t]{0.45\textwidth}
        \includegraphics[width=\linewidth]{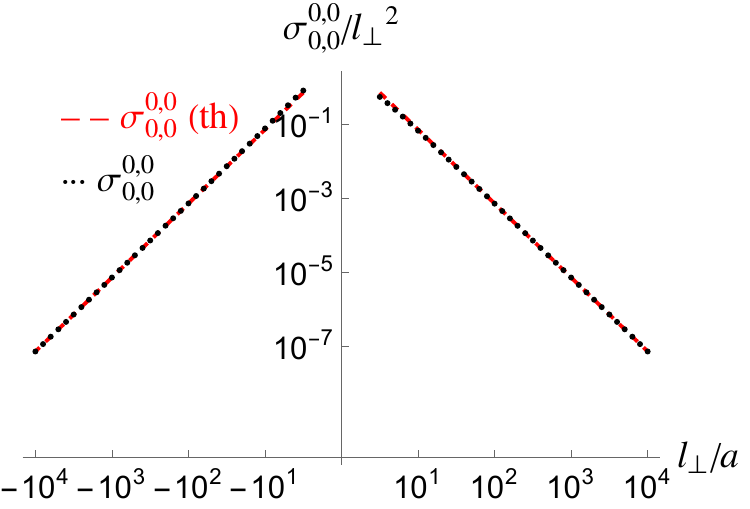}
    \end{minipage}
    \hfill
    \begin{minipage}[t]{0.45\textwidth}
        \includegraphics[width=\linewidth]{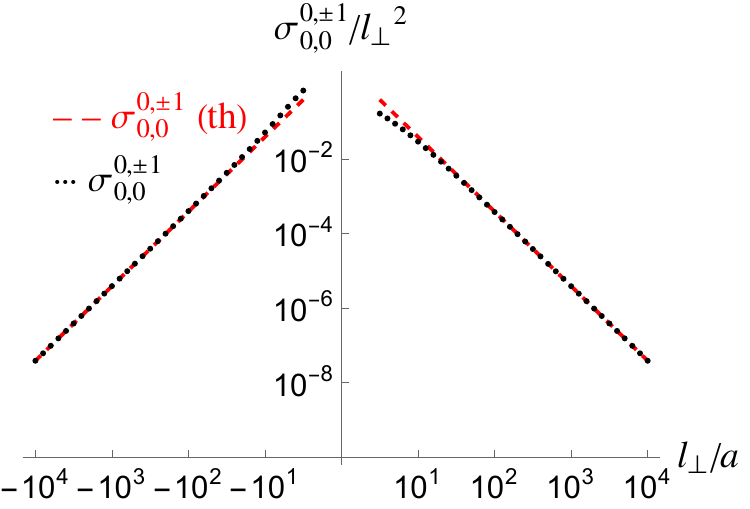}
    \end{minipage}
    \caption{Comparison between the numerical solutions and asymptotic solutions for the scattering parameters and cross sections in the 1D-3D mixed dimensional system away from the resonances. The top graphs show $a_{0,0;1,1}^{0,1;0,0}$ (left) and $a_{0,0;0,0}^{0,1;1,-1}$ (right) for $p\to1$ and mass ratio $u=0.15$. The black dot-dashed lines and blue dot-dashed lines represent the real part and the imaginary part of numerical results, while the red dash lines and brown dashed lines represent the real part and the imaginary part of the asymptotic results from Eqs.~\eqref{Re a 1d} and \eqref{Im a 1d}. The bottom graphs show $\sigma_{0,0}^{0,0}$ (left) and $\sigma_{0,0}^{0,1}$ (right) for $p=1.1$ and $u=0.15$. The black dot-dashed lines represent the numerical results, while the red dash lines represent the asymptotic results from \Eq{approximate sigma 1d}.}
    \label{fig2-3}
\end{figure*}
\subsection{Scattering Parameters}
To understand the scatterings in which the incident wave may \emph{not} be along the $z$ direction, we do a partial wave expansion of the $\psi_0$ defined in \Eq{psi0 1D3D}:
\begin{equation}\label{psi0 expand}
\psi_0=\sum_{l=0}^{+\infty}\sum_{m_B=-l}^{l}4\pi i^lY_l^{m_B*}(\theta_0,\phi_0)\psi_0^{l,m_B}(\bm\rho_A,\bm\rho_B,z_{AB}),
\end{equation}
\begin{equation}
\psi_0^{l,m_B}\equiv Y_l^{m_B}(\theta,\phi)j_l(k\widetilde{r}_B)\phi_{n,m}(\bm{\rho_A}),
\end{equation}
where $(\theta_0,\phi_0)$ represents the direction of ${\bm{k}}$ such that ${k}_{x}={k}\sin\theta_0\cos\phi_0$, ${k}_{y}={k}\sin\theta_0\sin\phi_0$, ${k}_{z}={k}\cos\theta_0$, and $(\theta,\phi)$ represents the direction of $\widetilde{\bm{r}}_B$ such that $\widetilde{r}_{Bx}=\widetilde{r}_{B}\sin\theta\cos\phi$, $\widetilde{r}_{By}=\widetilde{r}_{B}\sin\theta\sin\phi$, $\widetilde{r}_{Bz}=\widetilde{r}_{B}\cos\theta$. 
Since the scattered wave [the second term on the right hand side of \Eq{eq2-2}] depends linearly on the incident wave $\psi_0(\bm\rho_A,\bm\rho_B,z_{AB})$, we only need to determine the solution for the incident wave $\psi_0^{l,m_B}$. 
Substituting \Eq{psi0 expand} into \Eq{chi rho integral equation}, we find
\begin{align}
\chi(\bm\rho)=\sum_{l=0}^{+\infty}\sum_{m_B=-l}^{l}4\pi i^lY_l^{m_B*}(\theta_0,\phi_0)\chi_{n,m}^{l,m_B}(k,\rho)e^{i(m+m_B)\phi_\rho},
\label{chi nm lmB}
\end{align}
where $\chi_{n,m}^{l,m_B}(k,\rho)$ satisfies an integral equation:
\begin{align}
\notag&\frac{(2\pi)^{\frac32}l_{\perp}^3u}{a\sqrt{1+u}}\chi_{n,m}^{l,m_B}(k,\rho)+P\int_0^{+\infty}\rho'd\rho'\bigg[\mathcal G_{m+m_B}(\rho,\rho')\\
\notag&\times\chi_{n,m}^{l,m_B}(k,\rho')-\frac{4u\sqrt{2\pi u}l_\perp^3}{(1+u)^{\frac32}(\rho-\rho')^2(\rho+\rho')}E\Big(\frac{4\rho\rho'}{(\rho+\rho')^2}\Big)\\
&\times\chi_{n,m}^{l,m_B}(k,\rho)\bigg]=-Y_l^{m_B}(\frac{\pi}{2},0)j_l(k\rho)R_{n,m}(\rho).
\label{eq2-26}
\end{align}
Substituting \Eq{chi nm lmB} into \Eq{eq2-2}, we get
\begin{align}
    \Psi=\psi_0+\sum_{l=0}^{+\infty}\sum_{m_B=-l}^{l}4\pi i^lY_l^{m_B*}(\theta_0,\phi_0)\Psi_{n,m}^{l,m_B},
\end{align}
where
\begin{align}
    \notag\Psi_{n,m}^{l,m_B}&=\int G_E(\bm{\rho}_A,\bm{\rho}_B,z_{AB};\bm{\rho}',\bm{\rho}',0)\chi_{n,m}^{l,m_B}(k,\rho')\\
    &\quad\quad\times e^{i(m+m_B)\phi_{\bm\rho'}}d^2{\rho}',
\end{align}
and $\phi_{\rho'}$ is the angle from the $+x$ axis to $\bm\rho'\equiv(x',y')$
such that $x'=\rho'\cos\phi_{\rho'}$ and $y'=\rho'\sin\phi_{\rho'}$.
$\Psi_{n,m}^{l,m_B}$ can be partial-wave expanded at a large distance $|\widetilde{\bm{r}}_B|\gg l_\perp$, 
\begin{align}
\notag&\Psi_{n,m}^{l,m_B}=\sum_{n',m'}\sum_{l'=0}^{+\infty}a_{n,m;l,m_B}^{n',m';l',m_B'}(k)\phi_{n',m'}(\bm{\rho}_A)Y_{l'}^{m_B'}(\theta',\phi')\\
&\hspace{2.6cm}\times\frac{e^{ik'\widetilde{r}_B}}{i^{l'}\widetilde{r}_B}+O(\widetilde{r}_B^{-1}),
\end{align}
where $m_B'\equiv m+m_B-m'$, and
\begin{align}
\notag &a_{n,m;l,m_B}^{n',m';l',m_B'}(k)=16\pi^3l_\perp^3\sqrt{2\pi u}Y_{l'}^{m_B'}(\frac{\pi}{2},0)\int_0^{+\infty}\rho d\rho\\
&\hspace{2.4cm}\times j_{l'}(k'\rho)R_{n',m'}(\rho)\chi_{n,m}^{l,m_B}(k,\rho)
\label{eq2-25}
\end{align}
is the scattering parameter. The conservation of angular momentum requires that $m+m_B=m'+m_B'$. $a_{n,m;l,m_B}^{n',m';l',m_B'}(k)$ is nonzero only when $l-|m_B|$ and $l'-|m_B'|$ are both even, since $Y_l^{m}(\frac{\pi}{2},0)=0$ for odd $l-|m|$. We can prove that 
\begin{align}
    a_{n,m;l,m_B}^{n',m';l',m_B'}(k)=a^{n,m;l,m_B}_{n',m';l',m_B'}(k'),
\end{align}
where $k$ and $k'$ satisfy Eqs.~\eqref{E 1D3D} and \eqref{E 1D3D'} respectively for any certain energy $E$. The proof is similar to our proof of \Eq{TR symmetry 1D3D}.

The scattering amplitude and the scattering cross section can be expressed in terms of the scattering parameters:
\begin{align}
    \notag&f_{n,m}^{n',m'}(\bm{k},\bm{k}')=\sum_{l=0}^{+\infty}\sum_{m_B=-l}^{l}\sum_{l'=0}^{+\infty}4\pi i^{l-l'}Y_l^{m_B*}(\theta_0,\phi_0)\\
    &\hspace{2.2cm}\times Y_{l'}^{m_B'}(\theta',\phi')a_{n,m;l,m_B}^{n',m';l',m+m_B-m'}(k),
\end{align}
\begin{align}
    \notag&\sigma_{n,m}^{n',m'}(\bm k)=\frac{k'}{k}\sum_{l'=0}^{+\infty}\Bigg|\sum_{l=0}^{+\infty}\sum_{m_B=-l}^{l}4\pi i^lY_l^{m_B*}(\theta_0,\phi_0)\\
    &\hspace{2cm}\times a_{n,m;l,m_B}^{n',m';l',m+m_B-m'}(k)\Bigg|^2.
    \label{sigma in a 1d3d}
\end{align}

The scattering parameters $a_{0,0;0,0}^{0,0;0,0}(k)$ in the limit $k\approx0$ have been numerically computed in  Ref.~\cite{PhysRevLett.101.170401}. Here we focus on the $k>0$ case. \Fig{fig2-2} shows the scattering parameters $a_{0,0;1,1}^{0,1;0,0}(k)$, $a_{0,0;1,1}^{0,1;2,0}(k)$, $a_{0,0;0,0}^{0,1;1,-1}(k)$, and $a_{0,0;0,0}^{0,1;3,-1}(k)$ for $p$ being slightly greater than 1:
\begin{align}
    \frac{\hbar^2k^2}{2M_B}\equiv\hbar\omega+\frac{\hbar^2\delta k^2}{2M_B}\approx\hbar\omega\quad(p\approx1),
    \label{p->1 1d}
\end{align}
where $\delta k$ is small and positive.
According to Eqs.~\eqref{eq2-25} and \eqref{sigma in a 1d3d}, in the limits $\delta k\to 0^+$,
\beq
    a_{0,0;l,m}^{0,\pm1;l',m\mp1}(k)\propto\delta k^{l'},
\eeq
and
\beq
\sigma_{0,0}^{0,\pm1}(\bm k)\propto\delta k.
\eeq
These scattering parameters also contain a series of resonances, which are well described by \Eq{eq2-22} at $l_\perp/a\gg1$. The conservation of angular momentum indicates that only the resonances corresponding to $m_d=m+m_B$ appear in $a_{n,m;l,m_B}^{n',m';l',m_B'}(k)$.

\subsection{Approximate Solutions at Weak Interactions}
If $l_\perp/|a|\gg1$, away from the (very narrow) resonances we can solve \Eq{eq2-11} by using the iterative method. The leading-order approximation to the solution of \Eq{eq2-11} at $a\to0$ is
\begin{align}
\notag&\chi_{n,m}^{m'}(k_\perp,\rho)=-i^{m'-m}J_{m'-m}(k_\perp\rho)R_{n,m}(\rho)\frac{a\sqrt{1+u}}{2\pi u\sqrt{2\pi}l_\perp^3}\\
&\hspace{2.3cm}+O(a^2).
\label{eq2-20}
\end{align}
Substituting \Eq{eq2-20} into \Eq{f_s}, and then substituting the result into \Eq{eq53}, we find the leading-order approximation for $\sigma_{n,m}^{n',m'}(\bm k)$ at small $a$:
\begin{align}
\notag&\sigma_{n,m}^{n',m'}(\bm k)=16\pi^3a^2\frac{(1+u)k'}{uk}\sum_{s=-\infty}^{+\infty}\frac{(k'^2\rho\rho')^s}{(2s+1)!}\\
\notag&\times\int_0^{+\infty}\rho d\rho\,J_{s+m'-m}(k_\perp\rho)R_{n,m}(\rho)R_{n',m'}(\rho)\\
\notag&\times\int_0^{+\infty}\rho'd\rho'\,J_{s+m'-m}(k_\perp\rho')R_{n,m}(\rho')R_{n',m'}(\rho')\\
&\times F_{1:1;1}^{1:0;0}
\Bigg[\begin{aligned}
    s+1\hspace{0.1cm}:&\hspace{0.25cm} -\hspace{0.25cm};\hspace{0.25cm}- \hspace{0.25cm};\\s+\frac{3}{2}:&1+s;1+s;
\end{aligned}-\frac{k'^2\rho^2}{4},-\frac{k'^2\rho'^2}{4}\Bigg]+O(a^3).
\label{approximate sigma 1d}
\end{align}
We can similarly solve \Eq{eq2-26} at $l_\perp/|a|\gg1$ and away from the narrow resonances iteratively, and get
\begin{align}
\chi_{n,m}^{l,m_B}(k,\rho)=\xi_{n,m,1}^{l,m_B}(k,\rho)+\xi_{n,m,2}^{l,m_B}(k,\rho)+O(a^3),
\end{align}
where
\begin{align}
\xi_{n,m,1}^{l,m_B}(k,\rho)=-Y_l^{m_B}(\frac{\pi}{2},0)j_l(k\rho)R_{n,m}(\rho)\frac{a\sqrt{1+u}}{2\pi u\sqrt{2\pi}l_\perp^3},
\end{align}
and
\begin{align}
\notag\xi_{n,m,2}^{l,m_B}(k,\rho)=&-\int_0^{+\infty}\rho'd\rho'\xi_{n,m,1}^{l,m_B}(k,\rho')\mathcal G_{m_B+m}(\rho,\rho')\\
&\times\frac{a\sqrt{1+u}}{2\pi u\sqrt{2\pi}l_\perp^3}.
\end{align}
Substituting the above results into \Eq{eq2-25}, we find the leading-order expressions for the real part and the imaginary part of $a_{n,m;l,m_B}^{n',m';l',m_B'}(k)$ at small $a$:
\begin{align}
\notag&{\rm Re}\Big[a_{n,m;l,m_B}^{n',m';l',m_B'}(k)\Big]=16\pi^3l_\perp^3\sqrt{2\pi u}Y_{l'}^{m_B'}(\frac{\pi}{2},0)\\
&\times\int_0^{+\infty}\rho d\rho j_{l'}(k'\rho)R_{n',m'}(\rho)\xi_{n,m,1}^{l,m_B}(k,\rho)+O(a^2),
\label{Re a 1d}
\end{align}
and 
\begin{align}
\notag&{\rm Im}\Big[a_{n,m;l,m_B}^{n',m';l',m_B'}(k)\Big]=16\pi^3l_\perp^3\sqrt{2\pi u}Y_{l'}^{m_B'}(\frac{\pi}{2},0)\int_0^{+\infty}\rho d\rho\\
&\times j_{l'}(k'\rho)R_{n',m'}(\rho){\rm Im}\big[\xi_{n,m,2}^{l,m_B}(k,\rho)\big]+O(a^3).
\label{Im a 1d}
\end{align}

\Fig{fig2-3} shows the comparison between the numerical solutions and asymptotic solutions away from the resonances for the scattering parameters and cross sections. The top graphs show $a_{0,0;1,1}^{0,1;0,0}(k)$ and $a_{0,0;0,0}^{0,1;1,-1}(k)$ at $\delta k\rightarrow0$ and thus $p\rightarrow1$ [see \Eq{p->1 1d}]. The bottom graphs show $\sigma_{0,0}^{0,0}(\bm k)$ and $\sigma_{0,0}^{0,\pm1}(\bm k)$ for $p=1.1$. The numerical results are well-approximated by the asymptotic formulas in Eqs.~\eqref{Re a 1d}, \eqref{Im a 1d}, and \eqref{approximate sigma 1d}
at $l_\perp/|a|\gtrsim10$.

\subsection{Discussion}
The 1D-3D case exhibits richer finite-energy scattering physics than the 2D-3D system because the confined atom $A$ possesses both radial and angular degrees of freedom. The additional angular quantum number $m$ fundamentally changes the classification of scattering channels and confinement-induced resonances. Instead of being characterized solely by the radial excitation quantum number, the resonances are classified by both the radial and angular quantum numbers of the confinement-induced molecular states. The conservation of angular momentum in 1D-3D case further imposes strict selection rules on the scattering amplitudes and scattering parameters. Consequently, the finite-energy scattering parameters not only characterize the scattering strength but also encode the angular-momentum structure of the underlying confinement-induced molecular states. These results demonstrate that angular momentum provides an additional degree of freedom for controlling mixed-dimensional scattering and suggests new possibilities for experimentally identifying confinement-induced molecular states through channel-resolved scattering measurements.

\section{Conclusion} \label{conclusion}
In this work, we have developed a finite-energy scattering theory for ultracold atoms in mixed-dimensional geometries, with applications to both the 2D-3D and 1D-3D systems. While previous studies by Nishida and Tan established the zero-energy scattering theory for mixed-dimensional gases through the effective scattering length, the present work extends this framework to finite collision energies. We formulate the scattering amplitudes, introduce differential and total scattering cross sections appropriate for mixed-dimensional geometries, and generalize the effective scattering parameters beyond the zero-energy framework.

Our numerical calculations show nontrivial changes in resonance positions and strengths as the collision energy varies, including the strong suppression of selected resonance peaks. Such finite-energy behavior is not determined by the zero-energy effective scattering length alone. The evolution of scattering cross sections and scattering parameters with collision energy provides a more complete characterization of mixed-dimensional scattering. We also derived asymptotic formulas for the scattering parameters and cross sections at $l_\perp/|a|\gg1$, away from
the narrow resonances.

More fundamentally, the present work completes the theoretical description of two-body scattering in mixed-dimensional systems by extending the zero-energy framework established by Nishida and Tan to finite collision energies, where scattering amplitudes, scattering cross sections, and energy-dependent scattering parameters become the relevant physical observables. The resulting finite-energy formalism establishes a direct connection between the microscopic interaction and experimentally measurable scattering processes. We expect that the present formalism will also be useful for future studies of few-body and many-body physics in mixed-dimensional quantum gases, where finite-energy scattering plays an essential role.

\begin{acknowledgments}
This work was supported by the National Key R$\&$D Program of China Grant No. 2021YFA1400902,
the National Natural Science Foundation of China Grant No. 92365202,
and the National Key R$\&$D Program of China Grant No. 2019YFA0308403.
We thank Jiansen Zhang for discussions.

\end{acknowledgments}
\bibliography{main}% Produces the bibliography via BibTeX.

\end{document}